\documentclass[11pt]{article}
\usepackage{fullpage}
\usepackage{verbatim}
\usepackage{amsmath,amssymb,amsthm}
\usepackage{hyperref}
\usepackage{xcolor}
\usepackage[sort]{natbib}

\usepackage[linesnumbered,ruled,vlined]{algorithm2e}

\newtheorem{theorem}{Theorem}
\newtheorem{lemma}{Lemma}

\theoremstyle{definition}
\newtheorem{definition}{Definition}

\newcommand{\bR}{\mathbb{R}}
\newcommand{\cF}{\mathcal{F}}

\newcommand{\bI}{\mathbb{I}}
\newcommand{\bE}{\mathbb{E}}
\newcommand{\be}{\mathbf{e}}

\newcommand{\cV}{\mathcal{V}}
\newcommand{\cH}{\mathcal{H}}
\newcommand{\argmax}{\operatorname*{argmax}}
\newcommand{\wel}{\mathsf{wel}}
\newcommand{\opt}{\mathsf{opt}}
\newcommand{\gap}{\mathsf{gap}}
\newcommand{\tin}{\mathrm{in}}
\newcommand{\tout}{\mathrm{out}}
\newcommand{\rin}{{\rho_\tin}}
\newcommand{\rout}{{\rho_\tout}}
\newcommand{\Sin}{{S_\tin}}
\newcommand{\Sout}{{S_\tout}}

\usepackage[T1]{fontenc}
\usepackage[utf8]{inputenc}
\usepackage{lmodern}
\usepackage{microtype,booktabs,array,enumitem}

\title{Obviously Strategyproof Binary Allocation: the Power of Two Directions}
\author{
    Hanrui Zhang \\
    Chinese University of Hong Kong \\
    \texttt{hanrui@cse.cuhk.edu.hk}
}
\date{}

\begin{document}
\maketitle

\begin{abstract}
We study the power and limitations of obviously strategyproof (OSP) mechanisms in binary allocation, where $n$ agents each have a private, nonnegative value for being served, and the mechanism decides which set of agents to serve, as well as how much each agent pays.  The set of agents being served must be feasible: a public downward-closed set system captures all feasible sets.  Payments are signed: a positive payment means the agent pays the mechanism, while a negative one means the mechanism pays the agent.  We give a prior-free OSP mechanism which approximates the first-best welfare up to a factor of $O(\log \log n / \log \log \log n)$.  This is matched by a negative result in the Bayesian setting: even if agents have iid values whose distribution is known to the mechanism, there exists a hard family of instances where the best OSP mechanism loses a factor of $\Omega(\log \log n / \log \log \log n)$ against the first-best welfare in expectation.  These results separate OSP mechanisms with signed payments from ascending clock auctions in binary allocation: the latter class is known to admit a tight ratio of $\Theta(\log n / \log \log n)$ \citep{afshinmehr26}.  The additional power of OSP mechanisms comes from the descending direction, where the mechanism offers an agent a descending compensation in exchange for not being served, and the agent switches from taking the compensation to demanding service as the compensation offered reaches or drops below their value.
\end{abstract}

\clearpage

\tableofcontents
\clearpage

\section{Introduction}

{\em Binary allocation} is one of the cleanest and most fundamental settings for the study of (algorithmic) mechanism design.
The principal makes one binary allocation decision $x_i \in \{0, 1\}$ for each of $n$ agents --- agent $i$ is served iff $x_i = 1$ --- and charges a payment $p_i$.
Each agent $i$ has a private value $v_i \ge 0$ for being served.
The principal is constrained in terms of which agents they can feasibly serve simultaneously, which is captured by a downward-closed set system $\cF \subseteq 2^{[n]}$.
A set of agents can be feasibly served together iff the set is a member of the feasibility system $\cF$.
The goal is to maximize social welfare subject to incentive compatibility.

A specific focus of this line of research is on {\em simplicity}.
If we put no further restrictions on the mechanism, then the prior-free VCG mechanism already achieves the full first-best welfare pointwise.
The downside is that the mechanism puts considerable cognitive burden on the agents, requiring them to perform non-obvious reasoning (in the sense explained below) and explicitly report their precise values.
Sequential posted-price mechanisms, on the other hand, minimize such burden: each agent faces a single take-it-or-leave-it offer, and the underlying decision is straightforward.
Ascending clock auctions are a bit more flexible: each agent faces a personal price weakly increasing over time, and may decide to quit irrevocably when the price becomes too high (i.e., when the price surpasses their value).
Agents who remain active throughout are served, and pay their respective prices at termination.
\citet{li17} argues that such mechanisms (together with the intuitively simpler posted-price mechanisms) are still {\em strategically simple}, in the sense that agents never need to perform conditional reasoning (about other agents or future events) when making a decision to stay or quit.
In other words, at each decision, the worst thing that can happen to an agent when they follow the prescribed truthful strategy is no worse than the best thing that can happen when they deviate.
Mechanisms with the above (informal) property are said to be {\em obviously strategyproof (OSP)}.

As representative classes of OSP mechanisms, posted-price mechanisms and clock auctions have received enormous attention in the context of binary allocation.
Several important settings allow constant approximation of first-best welfare by these mechanisms \citep{chawla10,yan11,kw12,dfkl20,bikhchandani11}.
Even in the most general setting with otherwise unrestricted downward-closed feasibility systems, with independent agents and known prior distributions, sequential posted-price mechanisms achieve a ratio of $O(\log^2 n / \log \log n)$ with an adversarial arrival order, and one of $O(\log n / \log \log n)$ with a freely chosen arrival order \citep{rubinstein16,rs26,zhang26}.
Ascending clock auctions are known to further admit, after a series of improvements \citep{dgr17,cgs22,fggs22}, a prior-free ratio of $O(\log n / \log \log n)$ \citep{afshinmehr26}.
The common limitation, however, is clear: none of these families of mechanisms can break the $\Omega(\log n / \log \log n)$ barrier even for iid agents with a publicly known prior distribution \citep{afshinmehr26}.
This raises a natural question:
\begin{quote}
    \centering\em Is $\Theta(\log n / \log \log n)$ the full power of OSP mechanisms in binary allocation?
\end{quote}

\paragraph{Our results.}
The answer is no.
We show that fully general OSP mechanisms, when allowed to make payments to agents, can achieve an exponentially improved ratio of $O(\log \log n / \log \log \log n)$, and this is tight.
More concretely, we present a prior-free OSP mechanism that achieves this ratio pointwise, and a hard family of instances with iid agents that forces a loss of the same ratio.
These results pin down the precise power of OSP mechanisms in binary allocation, which turns out to be substantially greater than that of sequential posted-price mechanisms, or ascending clock auctions.
Note that our upper bound does not contradict the OSP lower bound by \citet{afshinmehr26}: they disallow payments to agents, which are crucial for our upper bound mechanism (see discussion below).
Indeed, this (payments to agents) is the price that one has to pay for an improved welfare guarantee, subject to the natural requirement of ex-post individual rationality.

The additional power that enables the better ratio is {\em descending compensations}.
\citet{li17} gives the following characterization of (finite) OSP mechanisms in binary allocation: roughly speaking, restricted to an agent $i$, the mechanism must offer either an ascending price, or a descending compensation.
In the former case, the agent irrevocably quits as soon as the price surpasses their value; in the latter, the agent is irrevocably served when the compensation drops below their value, and if the agent remains unserved at the end, they receive the compensation offered as their payment.
When the mechanism chooses the first operation for every agent, it essentially degenerates to an ascending clock auction.
Indeed, this appears to be the more flexible operation: since the feasibility system $\cF$ is downward-closed, excluding an agent from service does not otherwise restrict the mechanism's future options; irrevocably including an agent, on the other hand, may severely limit the mechanism's freedom to make future moves.
Somewhat counterintuitively, this seemingly petty additional power of offering descending compensations leads to a dramatically improved approximation ratio.
Our results separate OSP mechanisms, which can use both the ascending and the descending directions, from clock auctions limited to the ascending direction only --- hence the {\em power of two directions}.

\subsection{Technical Overview}

Our upper bound and lower bound are essentially independent technically.
Below we overview the respective constructions and arguments.
For notational simplicity, let $\gap(n) = \log \log n / \log \log \log n$ throughout, so the target tight ratio is $\Theta(\gap(n))$.

\subsubsection{Upper Bound}

\paragraph{Standard reductions.}
We first assume that all private values are from a discrete set $\cV = \{1, 2, 4, \dots, 2^\ell\}$ of size $\ell + 1$, where $\ell = \lceil \log n \rceil$.
This also implicitly assumes that we know the maximum private value upfront.
These assumptions are without loss of generality through standard reductions.
In particular, serving only the agent with the highest value (through either ascending or descending) with constant probability captures that value, and is good enough when the highest value contributes much of the first-best welfare.
Alternatively, if the highest value contributes a mild fraction of the first-best welfare, then we can afford to exclude that agent and learn their value.
More concretely, sampling half of all agents, excluding them right away, and learning all their values reveals the highest value with constant probability.
Conditioned on the highest value being sampled (call it $2^\ell$), the remaining first-best welfare is still a constant fraction in expectation, and the subsequent mechanism already knows the highest value.
Values below $1$ can be pruned because together they contribute at most $n = O(2^\ell)$.
Rounding all values down to powers of $2$ loses another constant factor.

\paragraph{The high-level plan.}
Our mechanism (after the reduction above) randomizes between a fixed {\em ascending branch}, which offers ascending (and in fact, fixed) prices to all agents, and a parametrized {\em descending branch} with random parameters (corresponding to different {\em instantiations} of the branch), which offers descending compensations to all agents.
The ascending branch is fairly standard, and the descending branch is the core of the entire mechanism and analysis.
We next give an intuitive description of how these branches and instantiations work together.

One may imagine that all the instantiations of the descending branch with different parameter choices run simultaneously.
They act like parallel and sequential sieves of different granularity, each capturing a fraction of ``input'' agents while leaving the remaining agents to the next layer.
The first $\Theta(\gap(n))$ sieves, the ``small'' ones, work in parallel on disjoint slices of agents, each converting a constant fraction of captured value into actual welfare.
These parallel small sieves then all feed into one ``big'' sieve that is more lossy: it takes in all remaining agents and captures most of them, but only converts $\Omega(1 / \gap(n))$ of the captured value into welfare.
Eventually, each agent falls through both layers of sieves independently with probability $O(1 / \log n)$, which roughly matches the probability that each agent contributes their value to the ascending branch, which offers uniformly random prices to each agent in the discrete value space $\cV$ and maximizes the sum of accepted prices among accepting agents subject to feasibility.
So the ascending branch harvests all agents that fall through both layers of the descending sieves, which contribute $\Omega(1 / \gap(n))$ of the first-best welfare in the regime that matters.
The loss of $\Theta(\gap(n))$ comes primarily from (1) the price of randomizing over the $\Theta(\gap(n))$ small sieves, (2) the loss of the big sieve when converting captured value into actual welfare, and (3) the fraction of welfare carried by agents harvested by the ascending branch.

Below we present the branches (particularly the descending branch) as blackbox primitives first, and then show, in more detail, how a mixture of these branches (and instantiations thereof) gives the desired guarantee.

\paragraph{The blackbox descending primitive.}
The descending branch, viewed from the outside, takes the following input parameters:
\begin{itemize}
    \item A partition of all agents into frozen {\em background} agents $B$ and active agents $[n] \setminus B$, together with a fixed {\em background weight} vector $w$ supported on $B$.
    \item {\em Input} and {\em output} rates $\rin$ and $\rout$, with the latter given in the form of $\rout = a^b$ where $a \ge \rin$ and $b$ is an integer (so $b$ must be large enough for $\rout$ to be sufficiently smaller than $\rin$).
\end{itemize}
The descending branch independently assigns each active agent to one of three {\em roles}: the ``market'' set $M$, the input set $\Sin$, and the output set $\Sout$, with probabilities proportional to $1$, $\rin$, and $\rout$ respectively.
It then excludes all agents in $\Sin$ and $\Sout$ and learns their values.
Only agents in $M$ are possibly served.
Note that $\Sin$, $\Sout$, and $M$ can be generated exogenously (at the right rates) as long as the roles of different agents are independent conditioned on the rest of the input.

Now we state the welfare guarantee of the descending branch.
For each vector $z \in \bR_+^n$, and set $S \subseteq [n]$, let $z(S) = \sum_{i \in S} z_i$, and $z_S$ be $z$ restricted to $S$, i.e., $(z_S)_i = z_i$ if $i \in S$, and $0$ otherwise.
Let $\opt(z) = \max_{S \in \cF} z(S)$.
Let the (random) welfare produced by the descending branch be $\wel(B, w, \rin, \rout = a^b)$.
The descending branch guarantees:
\[
    (b + 2) \bE[\wel(B, w, \rin, \rout = a^b)] \ge \bE[\opt(w + v_\Sin)] - \bE[\opt(w + (b + 2) v_\Sout)].
\]
Intuitively, given the background weights $w$, and up to some (eventually manageable) losses, the difference between the input value $v_\Sin$ and the output value $v_\Sout$ is captured by the descending branch.

\paragraph{The mixture and its welfare guarantee.}
The mixture crucially exploits the fact that the roles can be exogenous.
We will focus on the descending branch first, which runs with constant probability.
The mechanism samples each agent with probability $1/2$, excludes sampled agents and learns their values.
Let $m = \Theta(\gap(n))$ be a properly chosen parameter.
Each sampled agent goes to $S_0$, $S_1$, or $S_2$ independently with probabilities $1 - 1/m - 1/m^m$, $1/m$, and $(1/m)^m = O(1 / \log n)$ respectively.
Here, $S_0$ is the densest set in expectation (containing almost every sampled agent), followed by $S_1$, and then by $S_2$.
The plan is to apply a series of descending instantiations as parallel and telescoping small sieves to capture the difference $\opt(v_{S_0}) - \opt(4v_{S_1})$, and then a separate instantiation as a big sieve to (in a rough, in-expectation sense) capture $\Omega(1 / \gap(n))$ of $\opt(v_{S_1}) - \opt((m + 2) v_{S_2})$.
The remainder is harvested (again in a rough, in-expectation sense) by the ascending branch.

For the first step to work, we further assign each agent $i \in S_0 \cup S_1$ into one of $m$ slices (say $s_i \in [m]$), independently and uniformly at random.
For each $j \in [m]$, let $S_{0, j} = \{i \in S_0 \mid s_i = j\}$, and $S_{1, j} = \{i \in S_1 \mid s_i = j\}$.
Let $S_{0, >j} = \bigcup_{j' > j} S_{0, j'}$ and $S_{1, <j} = \bigcup_{j' < j} S_{1, j'}$.
The background set for group $j$ is $B_j = [n] \setminus (M \cup S_{0, j} \cup S_{1, j})$, and the weights $w_j = v_{S_{0, >j}} + 4 v_{S_{1, <j}}$ (the factor $4$ will be explained soon).
The mechanism chooses a uniformly random slice $j$ and runs the descending primitive with $B_j$, $w_j$, $\Sin = S_{0, j}$, and $\Sout = S_{1, j}$.
The corresponding input and output rates are $\rin = (1 - 1/m - 1/m^m) / m$, and $\rout = (1/m)^2$.
The descending primitive then guarantees:
\[
    4 \bE[\wel(B_j, w_j, \rin < 1/m, \rout = (1/m)^2)] \ge \bE[\opt(w_j + v_{S_{0, j}})] - \bE[\opt(w_j + 4 v_{S_{1, j}})].
\]
In words, the instantiation takes in $S_{0, j}$ and outputs $S_{1, j}$, while replacing $v_{S_{0, j}}$ by $4v_{S_{1, j}}$ in the background weights.
The choice of $w_j$ makes sure the terms on the right hand side telescope.
Summing the above guarantee over $j \in [m]$, we get:
\begin{align*}
    4 \sum_{j \in [m]} \bE[\wel(B_j, w_j, \rin < 1/m, \rout = (1/m)^2)] & \ge \bE[\opt(v_{S_0})] - \bE[\opt(4v_{S_1})] \\
    & = \bE[\opt(v_{S_0})] - 4 \bE[\opt(v_{S_1})].
\end{align*}
Note that the actual expected welfare must be discounted by an additional factor of $1/m$, which accounts for the cost of randomizing over the $m$ slices.
This step is already good enough when, say, $\bE[\opt(v_{S_0})] \ge 5 \bE[\opt(v_{S_1})]$.

Now focus on the case where the first step is not good enough, i.e., $\bE[\opt(v_{S_1})] = \Omega(1) \cdot \bE[\opt(v_{S_0})]$.
The second step then runs, with constant probability, the descending primitive with the background set $B = [n] \setminus (M \cup S_1 \cup S_2)$, $\Sin = S_1$, and $\Sout = S_2$.
The corresponding input and output rates are $\rin = 1/m$ and $\rout = (1/m)^m$.
This guarantees
\[
    (m + 2) \cdot \bE[\wel(B, 0, \rin = 1/m, \rout = (1/m)^m)] \ge \bE[\opt(v_{S_1})] - (m + 2) \cdot \bE[\opt(v_{S_2})].
\]
This step alone is good enough when, say, $\bE[\opt(v_{S_1})] \ge 2(m + 2) \cdot \bE[\opt(v_{S_2})]$.

Finally, if both steps above are not good enough, it must be the case that $\bE[\opt(v_{S_2})] = \Omega(1 / m) \bE[\opt(v)]$.
The ascending branch then gets a constant fraction of this quantity.

\paragraph{The actual descending mechanism.}
Now we discuss the actual mechanism that implements the descending primitive.
Recall that all agents in both $\Sin$ and $\Sout$ are excluded, and their values are learned.
The mechanism further generates {\em visit prices} for these agents, which might be lower than their values.
For $i \in \Sin$, the visit price $u_i = v_i$.
For $i \in \Sout$, the visit price $u_i$ is generated by the following random procedure: starting from $u_i = v_i$, repeatedly flip a fair coin.
On heads, stop and freeze $u_i$; on tails, let $u_i \gets u_i / 2$ (and stop at $u_i = 1$).
This ensures that for each $\cV \ni t \le v_i$, $\Pr[u_i = t \mid i \in \Sout] \ge t / (2v_i)$.
These random visit prices create symmetry between $\Sout$ and the market agents $M$, which helps in the analysis.

The mechanism scans all possible values in $\cV$ in descending order.
At each possible value / price $q \in \cV$, it visits (1) all agents in $M$ that have not yet accepted an offer (explained later), and (2) all agents $i$ in $\Sin$ and $\Sout$ whose $u_i = q$.
These visits are ordered by the agents' indices (or any other public order).
When visiting an agent $i$ at price $q$, two {\em tests} are performed to decide whether to make the agent an offer of $q$ (which is hypothetical if $i \in \Sin \cup \Sout$).
These tests are determined by two running weight vectors maintained throughout the mechanism, $x$ and $y$, as well as the set $W$ of served agents (or winners) so far.
We also extend the definition of $\opt$ to allow restrictions: for a vector $z$ and feasible set $S \in \cF$ of agents,
\[
    \opt(z \mid S) = \max_{T \in \cF: S \subseteq T} z(T).
\]
Recall that $w$ is the background weight vector, and $\rout = a^b$ is the rate of inclusion in $\Sout$, both given as input.
Initially, $x = w + v_\Sin$ and $y = w + (b + 2) v_\Sout$.
Upon visiting $i$, set $x_i = y_i = 0$, and then let
\[
    c^\tin_i = \bI[\opt(x + q \be_i \mid W) > \opt(x \mid W)], \quad c^\tout_i = \bI[\opt(y + (b + 1) q \be_i) > \opt(y)].
\]
Here, $\bI[\cdot]$ is the indicator, and $\be_i$ is the $i$-th unit vector.
Intuitively, $c^\tin_i = 1$ means including $i$ at $q$ would increase the running optimum with respect to $x$, and $c^\tout_i = 1$ means $i$ would strictly improve the optimum with respect to $y$ if we count $(b + 1) q$ as its weight.
These choices make the analysis work, as sketched below.

The mechanism makes $i$ an offer at $q$ if $c^\tin_i = c^\tout_i = 1$.
A market agent $i$ accepts the offer iff $v_i \ge q$, in which case $i$ is served, added to $W$, and no longer visited in the future; any market agent who remains active (i.e., not served) throughout is compensated at their latest offer ($0$ if none has been made).
If $i \in \Sin$, we may instead {\em mark} $i$ at $q$ depending on $c^\tin_i$ and $c^\tout_i$: if $c^\tin_i = 1$ and $c^\tout_i = 0$, we mark $i$ deterministically; if $c^\tin_i = c^\tout_i = 0$, we mark $i$ randomly with probability $\rout = a^b$.
A marked agent $i$ also changes the running weights $x$ and $y$: we set $x_i = y_i = (b + 1) q$.
In all of these cases, $x_i = y_i$ after the mechanism is done with agent $i$, and in particular, $x = y$ when the mechanism terminates.
Once again, these choices are optimized to make the analysis work.
Essentially, they help create symmetry between market agents and sampled ones, so we can compare their respective contributions to the actual welfare collected, and a potential function (discussed below) that acts as the benchmark.
The mechanism then proceeds to the next agents to be visited at the same price $q$, and then smaller possible prices, until it finishes all possible prices.

\paragraph{The analysis at a glance.}
The analysis tracks the following potential: $\Phi = \opt(x \mid W) - \opt(y)$, where $W$, $x$, and $y$ all change throughout the execution of the mechanism.
It proceeds roughly in three steps:
\begin{itemize}
    \item Initialization: before processing any agent (market or sampled), the initial potential is large enough.
    In fact, it is simply
    \[
        \Phi_\mathrm{init} = \opt(w + v_\Sin) - \opt(w + (b + 2)v_\Sout).
    \]
    At the same time, the terminal potential is non-positive:
    \[
        \Phi_\mathrm{term} = \opt(x \mid W) - \opt(y) = \opt(x \mid W) - \opt(x) \le 0,
    \]
    where $W$ is the set of all market agents served by the mechanism, and $x = y$ when the mechanism finishes.
    So the decrease of the potential is at least
    \[
        \Phi_\mathrm{init} - \Phi_\mathrm{term} \ge \opt(w + v_\Sin) - \opt(w + (b + 2)v_\Sout).
    \]
    Observe that the expectation of this lower bound gives precisely the right hand side of the welfare guarantee of the descending primitive.
    So intuitively, all this decrease is converted into welfare up to a factor of $(b + 2)$.
    The additional factor comes from the following steps.
    \item Conversion: let $\wel = \wel(B, w, \rin, \rout = a^b) = v(W)$ for the final set $W$ of served agents.
    Consider the following loss
    \[
        \Delta = \sum_{i \in \Sin:\, c^\tin_i = c^\tout_i = 1} v_i - b \sum_{i \in \Sin:\, c^\tin_i = 1,\, c^\tout_i = 0} v_i - \sum_{i \in \Sout:\, c^\tout_i = 1} u_i.
    \]
    Tracking the change to $\Phi$ after processing each agent $i$, it is not hard to show
    \[
        \Phi_\mathrm{init} \le \Phi_\mathrm{init} - \Phi_\mathrm{term} \le \wel + \Delta.
    \]
    In fact, the mechanism is in part engineered to make the above bound valid.
    \item Adaptive comparison: with the first two steps established, it remains to show that $\Delta$ is at most $(b + 1)$ times $\wel$ in expectation.
    This is the most technical single step in the entire upper bound proof.
    We sketch the step in more detail below.
\end{itemize}

\paragraph{Adaptive comparison.}
The key working lemma is a bound on a ``non-uniform differentiation'' of $\Delta - (b + 1) \wel$, which is the quantity whose expectation we want to bound below $0$.
For this part of the analysis, let $W$ be the final set of served agents.
For each $i \in W$, let $q_i$ be the price accepted by $i$, and $r_i(t) = (b + 1) v_i / t$ for each $\cV \ni t \le v_i$.
Recall that $\cV = \{1, 2, 4, \dots, 2^\ell\}$.
For each $j \in \{0, 1, \dots, \ell\}$, let $\Sin^j = \{i \in \Sin \mid v_i \ge 2^j\}$, $\Sout^j = \{i \in \Sout \mid u_i \ge 2^j\}$, and $W^j = \{i \in W \mid q_i \ge 2^j\}$, and define
\[
    \delta_j = \sum_{i \in \Sin^j} c^\tin_i c^\tout_i - b \sum_{i \in \Sin^j:\, c^\tin_i = 1,\, c^\tout_i = 0} 1 - \sum_{i \in \Sout^j} c^\tout_i - \sum_{i \in W^j} r_i(q_i).
\]
The first $3$ terms correspond to a slice of $\Delta$, and the last corresponds to a slice of $\wel$.
To connect $\delta_j$ back to $\Delta - (b + 1) \wel$, simply observe that
\[
    \delta_0 + \sum_{j \in [\ell]} 2^{j - 1} \delta_j = \Delta - (b + 1) \wel.
\]
The working bound says, for each $j$, $\bE[a^{-\delta_j}] \le 1$ (recall that $\rout = a^b$), which implies $\bE[\delta_j] \le 0$.
Plugged into the above sum, this immediately implies $\bE[\Delta] \le (b + 1) \bE[\wel]$, closing the entire proof.
Finally, we briefly explain below how the bound on $\bE[a^{-\delta_j}]$ is established.

\paragraph{Bounding $\bE[a^{-\delta_j}]$.}
Fix $j$.
Imagine assigning a weight of $a^{-\delta_j}$ to a prefix of an execution of the mechanism, or a {\em script} (call it $s$, whose probability of happening is $\Pr_\mathrm{mech}[s]$) up to price $2^j$.
Note the explicit reference to the original ``mech'' probability space, since soon we will introduce a new auxiliary probability space.
We want to show that $\bE_\mathrm{mech}[a^{-\delta_j}] = \sum_s \Pr_\mathrm{mech}[s] \cdot a^{-\delta_j(s)} \le 1$ (note that $s$ uniquely determines $\delta_j$).
It helps conceptually to observe that $\Pr_\mathrm{mech}[s] \cdot a^{-\delta_j(s)}$ can be distributed to individual agents (with each agent contributing a factor), so the target bound can be established by relaxing each agent separately (despite dependence across them).

To accomplish this goal, we map each script $s$ to a subset of an auxiliary probability space, such that different scripts map to disjoint subsets of the auxiliary space.
Conceptually, this is a one-to-many coupling with some spare room, since not every point in the auxiliary space is necessarily covered by one script.
Fixing a script $s$, each agent $i$ is associated with a set of symbols $\Sigma_{s, i}$ depending on what happens to $i$ in $s$.
These sets of symbols are subsets of a common alphabet $\Sigma$, with a designated probability distribution over it for each agent $i$.
These distributions also induce a distribution over sequences of independent symbols.
Each script $s$ is naturally associated with a set of sequences by taking the sequential product of $\Sigma_{s, i}$.
Note that the auxiliary probability space is a product space over agents, although the original ``mech'' space is not (because the execution of the mechanism correlates agents).

Let $T_s \subseteq \Sigma^*$ be the subset of sequences corresponding to a script $s$.
The construction satisfies two properties:
\begin{itemize}
    \item For each script $s$, $\Pr_{\mathrm{aux},\, t}[t \in T_s] \ge \Pr_\mathrm{mech}[s] \cdot a^{-\delta_j(s)}$.
    In particular, the construction guarantees that the contribution to $\Pr_\mathrm{mech}[s] \cdot a^{-\delta_j(s)}$ by each agent $i$ is no larger than $\Pr_{\mathrm{aux},\, \sigma_i}[\sigma_i \in \Sigma_{s, i}]$.
    The property then follows by multiplying over $i$.
    \item For two different scripts $s$ and $s'$, $T_s \cap T_{s'} = \emptyset$.
\end{itemize}
The target bound on $\delta_j$ follows immediately:
\[
    \bE[a^{-\delta_j}] = \sum_s \Pr_\mathrm{mech}[s] \cdot a^{-\delta_j(s)} \le \sum_s \Pr_{\mathrm{aux},\, t}[t \in T_s] \le \Pr_{\mathrm{aux},\, t}\left[t \in \bigcup_s T_s\right] \le 1.
\]
Many of the (seemingly mysterious) choices of parameters are to make this argument go through.
Details can be found in the full proof.

\subsubsection{Lower Bound}

The lower bound construction shares the same high-level structure with the lower bound for ascending clock auctions by \citet{afshinmehr26}.
It involves different choices of parameters to defeat both ascending and descending mechanisms.
The overall structure is also optimized to make the proof as modular as possible.
In particular, the feasibility system is fixed first through a probabilistic argument, largely independent of the value distributions.
We then apply concentration inequalities and union bounds on this fixed system for any given mechanism, which gives a high-probability bound on its welfare.
We briefly review the construction first, and then sketch the argument that forces the target bound.

\paragraph{Relaxing OSP mechanisms to query policies.}
For our purposes, the OSP restrictions on the mechanism can be substantially relaxed, which makes the overall argument cleaner.
We present the relaxation first, which also motivates the construction.
Suppose the value space (the collection of possible values) is finite, which is in fact the case in our construction.
We consider {\em query policies} that perform sequential queries to individual agents.
Each query concerns one possible value of one agent.
If the queried value coincides with the agent's actual value, then the policy learns this value and must decide immediately whether to serve or exclude the agent.
Otherwise, the queried value is pruned from the set of remaining possible values of this agent, and no further decision needs to be made at this point.
Queries to different agents can be interleaved in an adaptive way.

Every OSP mechanism can be turned into a query policy.
To see why, imagine all possible (prescribed truthful) executions of an OSP mechanism, which form a tree where one agent acts at each node, together with the running sets of possible values of each agent at each node of this tree.
At a node, when the acting agent $i$ takes different (prescribed truthful) actions for two different possible values $v_i^- < v_i^+$, OSP requires that either the lower possible value $v_i^-$ leads to certain exclusion from the final set of served agents (across all values of other agents that are still possible at this node), or the higher possible value $v_i^+$ leads to certain inclusion.
Call such a pair a {\em discriminating pair}, and whichever of the two values, $v_i^-$ and $v_i^+$, that leads to a certain allocation decision the {\em anchor value} (if the two values both do, pick either one).
Below we will translate the OSP mechanism into a query policy in a top-down manner by repeatedly identifying discriminating pairs and querying the corresponding anchor values.

Now we sketch the translation procedure.
The query policy we construct is essentially a decision tree that refines the OSP tree.
In particular, it tracks the execution of the OSP mechanism and maintains its own running sets of possible values, which are subsets of those maintained by the OSP mechanism.
Fix one node in the OSP tree, where agent $i$ acts.
Multiple queries to agent $i$ may originate from this particular node.
At the node, as long as a discriminating pair $(v_i^-, v_i^+)$ exists in the running set of possible values for agent $i$ maintained by the query policy, we pick any such pair and construct a query that concerns the anchor value.
If the query hits the anchor value, the query policy immediately commits to the corresponding inclusion or exclusion; otherwise, it simply prunes the anchor value from the running set it maintains.
In the latter case, the query policy continues with the current node until no discriminating pair exists.

When no discriminating pair exists in the running set maintained by the query policy, the node is trivial from the perspective of the query policy, because the acting agent $i$ can only play one possible action, providing no further information to the query policy.
Then, the query policy moves down the OSP mechanism tree guided by the only possible action, until it reaches another node where at least one discriminating pair exists.
It then repeats the construction described above.
Note that the query policy is generally not implementable as an OSP mechanism.
Rather, it pointwise implements precisely the allocations of the OSP mechanism, and thus gives the same welfare guarantee.
Our lower bound construction is tailored to query policies.
In particular, we will exploit the fact that a query policy involves at most $n |\cV|$ meaningful queries in any single execution, since every meaningful query prunes at least one possible value (and upon a hit, the entire set) from one agent's running set of possible values.

\paragraph{The randomized tree construction.}
We start with essentially the same randomized construction of tree-based feasibility systems as the one for clock auctions \citep{afshinmehr26}.
The parameters are chosen differently to balance hardness for ascending mechanisms and descending mechanisms (the construction that forces ascending clock auctions to lose a factor of $\Omega(\log n / \log \log n)$ is easy for descending mechanisms).
The construction is top-down, with $\ell + 1 = O(\log n)$ levels ($0, 1, \dots, \ell$) in total (note that $\ell$ here is different from the choice in the upper bound).
The root at level $0$ contains all agents.
It has numerous children that are constructed symmetrically.
Each child inherits a subset of the agents contained by the parent, where each agent is inherited independently with probability $1 / \ell$.
The same operation is then applied to each level-$1$ node (i.e., children of the root) to create and populate level-$2$ nodes.
Within a level $j$, all nodes have the same number $\ell^{b_j}$ of children (call it the {\em branching factor}, and $b_j$ the {\em branching exponent}).
Different levels have different branching factors.
The maximal feasible sets are the (maximal ones among) sets of agents contained by the leaves.
This part of the construction concerns only the public feasibility system $\cF$.
The value distribution will be specified later.

\paragraph{The existence of a deterministic hard instance.}
We then derandomize the construction and show that it gives a deterministic hard tree with positive (and in fact, high) probability.
Let $N_u$ be the set of agents contained by node $u$.
Let $m = \Theta(\gap(n))$ be the target gap ($\ell$ in fact should depend on $m$).
A hard tree has the following properties for each level $0 \le j < \ell$:
\begin{itemize}
    \item {\bf Size.}
    Every level-$j$ node $u$ has $n / (2\ell^j) \le |N_u| \le 2n / \ell^j$, i.e., the number of agents in $N_u$ is within a factor of $2$ of its expectation.
    \item {\bf Inheritance.}
    For each level-$j$ node $u$, and arbitrary disjoint sets $A, B \subseteq N_u$ where $|A| \le b_j / 4$, $|B| = \ell b_j / 8$, there exists a child $v$ of $u$ such that $A \subseteq N_v$ and $|B \cap N_v| \ge m b_j$.
    Here, $A$ is much smaller than $B$, which means it is much more likely that a larger fraction of $A$ is inherited by some child of $u$.
    Accordingly, the property requires some child to inherit the whole $A$, and a significant part of $B$.
    \item {\bf Sparsity.}
    \begin{itemize}
        \item[(i)] For each set of agents $A \subseteq [n]$ where $|A| > 2 b_j$, fewer than $n$ level-$(j + 1)$ nodes $v$ satisfy $A \subseteq N_v$.
        That is, only a few level-$(j + 1)$ nodes can contain a chosen large enough set of agents.
        \item[(ii)] For each weight vector $w \in [0, 2\ell^{-2(j + 1)}]^n$, fewer than $n$ level-$(j + 1)$ nodes $v$ satisfy
        \[
            w(N_u) / \ell \le 10 \ell d, \quad w(N_v) > w(N_u) / \ell + d,
        \]
        where $u$ is the parent of $v$, and $d = \Omega(\sqrt{n})$ is a properly chosen parameter whose precise dependency is omitted here.
        That is, subject to some scale conditions, only a few parent-child pairs exist where the child's inherited total weight is significantly larger than its expectation.
    \end{itemize}
\end{itemize}
The existence of a hard tree is established via tail bounds concerning each one of these properties, together with appropriately applied union bounds.
These properties are all we need of the feasibility system to force the target gap.
From now on, we fix any hard tree with the properties described above.

\paragraph{The hard value distribution.}
Agents' private values are iid, generated in the following way.
For notational cleanliness, each agent $i$ is assigned a random {\em rank} $r_i \in \{0, \dots, \ell - 1\}$, where $\Pr[r_i = j]$ is proportional to $q_j = \ell^{3j}$.
In other words, $\Pr[r_i = j] = q_j / Q$ where $Q = \sum_{0 \le j < \ell} \ell^{3j}$.
The space of possible values is $\cV = \{1, \ell^{-2}, \ell^{-4}, \dots, \ell^{-2(\ell - 1)}\}$, and agent $i$'s value is simply $v_i = \ell^{-2r_i}$.
Below we will focus on uncertainty in terms of ranks, rather than values, since there is a bijection between the two.

\paragraph{Scores for agents and nodes.}
Recall that we bound the performance of query policies on the fixed hard tree, rather than OSP mechanisms.
We define scores for agents, which extend naturally to nodes.
They help us track the progress of a query policy.
A query policy proceeds in discrete steps, and there are at most $n \ell$ of them.
Fix a query policy and consider some time $t$, i.e., $t$ steps have been taken by the policy.
Condition on the history so far.
Let $R_{t, i}$ be the running set of possible ranks for an uncertain agent $i$, and $Q_{t, i} = \sum_{j \in R_{t, i}} q_j$ the total weight of these possible ranks.
For each agent $i$ at level $j$, let $k = |\{j' \in R_{t, i}: j' \ge j\}|$ locally, and define the score
\[
    s_{t, i, j} = \begin{cases}
        Q_{t, i}^{-1} \left(\bI[k > 0] \cdot (\ell^j + (k - 1) \ell^{j - 1}) + \sum_{j' \in R_{t, i}:\, j' < j} \ell^{j'}\right),& \text{if }i\text{ is uncertain} \\
        v_i \cdot \bI[r_i < j], & \text{if } i \text{ is served} \\
        0, & \text{if } i \text{ is excluded}.
    \end{cases}
\]
The score of a node $u$ at level $j$ is then simply $S_{t, u} = \sum_{i \in N_u} s_{t, i, j}$.

Note that there is a leaf $u$ that contains all served agents so far, whose score $S_{t, u}$ is at least the welfare collected by the policy up to time $t$.
Accordingly, if we can upper bound the score of all leaves, that translates directly to an upper bound of the welfare of the query policy.
Also importantly, the choice of $s_{t, i, j}$ ensures that, conditioned on the history so far, if the policy queries agent $i$ next, then $\bE[s_{t + 1, i, j}] \le s_{t, i, j}$ (this follows from a simple calculation considering hits and misses separately).
This martingale-like property allows us to apply a tailor-made tail bound on the node scores $S_{t, u}$ over time that shows any one of them is very unlikely to rise dramatically (i.e., by more than $d$ additively).
The remaining problem is that there are too many nodes in total and we cannot afford to union bound over all of them.
We must identify the ones that truly matter, and argue that the total number of such nodes is small enough.

\paragraph{Identifying tracked nodes and bounding the query policy.}
Let $W_t$ be the set of winners chosen by the query policy by time $t$.
We consider parent-child pairs $(u, v)$ where $W_t \subseteq N_v$, $S_{t, v} \le 10 \ell d$, and $S_{t, v} > S_{t, u} + 3d$.
Both parts of the sparsity property of the fixed hard tree together ensure that there are only $O(\ell n)$ such pairs.
For such a pair, call the child $v$ an {\em exceptional node}.
The nodes that we need to track explicitly are the root from the very beginning, and every exceptional node at every time (it may cease to be exceptional later, which does not matter).
The total number of tracked nodes is $O((n \ell)^2)$, since at every time $t$, $O(n \ell)$ exceptional nodes exist, and there are at most $n\ell$ steps in total.
This is a number that the union bound can afford.
So, with high probability the following holds uniformly: whenever we start tracking a node at time $t$, its score at any later time exceeds its score at time $t$ by at most $d$.
We condition on this event.

Now imagine the execution of the query policy, which terminates in $T$ steps.
We induct on the level $j$ (starting from $0$) and argue that the score of each node $u$ which contains the eventual winners (i.e., $W_T \subseteq N_u$; call such a node {\em compatible}) is bounded by $S_{t, u} \le (4\ell + 5j) d$.
Suppose we are done with levels $\le j$ and working on level $j + 1$.
Consider a compatible node $v$ whose parent is $u$ (which must also be compatible).
If $S_{t, v} \le (4\ell + 5j + 3) d$ at every time $t$, then we are done.
Otherwise, there must be a time $t > 0$ when $S_{t, v}$ first exceeds $(4\ell + 5j + 3) d$, which necessarily makes $v$ exceptional at time $t$ because its parent $u$ has $S_{t, u} \le (4\ell + 5j) d < S_{t, v} - 3d$.
We can control the subsequent increase beyond $(4\ell + 5j + 3) d$, because of the event being conditioned on, and the fact that the score can increase by at most $1$ at any time.
This finishes the induction, and upper bounds any query policy by $O(\ell d)$, which extends to any OSP mechanism.

\paragraph{Bounding the first-best welfare and closing the argument.}
Finally, using the inheritance property of the hard tree, one can show that there exists a leaf with enough total value.
More concretely, every level-$j$ node contains in expectation enough rank-$j$ agents, so because of concentration, with high probability, for every $j$, every level-$j$ node holds enough rank-$j$ agents.
The inheritance property allows one to propagate a significant fraction of its rank-$0$ agents to one of its level-$1$ children, which can further propagate all the inherited rank-$0$ agents, as well as a significant fraction of its rank-$1$ agents to one of its level-$2$ children, etc.
Eventually, some leaf inherits a significant fraction of the rank-$j$ agents contained by its level-$j$ ancestor simultaneously for all $j$, which gives total value of $\Omega(m \ell d)$.
This creates a gap of $\Omega(m) = \Omega(\gap(n))$, which concludes the lower bound.

\subsection{Further Related Work}

\paragraph{Simple mechanisms for binary allocation.}
Clock auctions have been studied for matroid feasibility systems and spectrum reallocation \citep{bikhchandani11,milgrom20}.
For general downward-closed feasibility systems, \citet{dgr17} give a nearly logarithmic lower bound for deterministic clock auctions and \citet{cgs22} give a logarithmic upper bound.
Other work studies how randomization, prior information, and predictions affect welfare \citep{fggs22,zhang25,gst25}.
The closest result is due to \citet{afshinmehr26}, who establish a tight $\Theta(\log n/\log\log n)$ approximation ratio for randomized clock auctions, and extend their iid lower bound to ex post individually rational OSP mechanisms that never pay agents.

Sequential posted-price mechanisms \citep{chawla10,yan11} use threshold decisions familiar from prophet inequalities \citep{samuel84,kw12,dfkl20}.
With agents arriving in uniformly random order, the corresponding selection problems are the prophet secretary problem with known independent priors \citep{esfandiari17} and the secretary problem without priors \citep{bik07,lachish14,fsz15,singla26}.
For general downward-closed feasibility systems, \citet{rubinstein16} obtains an $O(\log n)$ approximation for the secretary problem with binary values and \citet{rs26} extend it to arbitrary values.
With known independent priors, \citet{zhang26} shows that the loss is still $\Omega(\log n)$ in random order but drops to $O(\log n/\log\log n)$ when the algorithm chooses the order.

\paragraph{Obvious strategyproofness.}
\citet{li17,li19} introduces obvious dominance and characterizes OSP mechanisms for binary allocation in terms of personal clocks.
Subsequent work studies OSP in matching and voting \citep{ashlagi18,bade17,troyan19}, the role of planning ahead \citep{pycia23}, and the complexity of deciding OSP implementability \citep{golowich21}.
Algorithmic work studies approximation in scheduling, facility location, and set systems \citep{fv21,fmpv23}, and relates ascending and descending clocks in binary allocation to forward and reverse greedy algorithms \citep{fpv25}.
For combinatorial auctions with additive or unit-demand bidders, randomization allows constant approximations \citep{ron25} despite tight impossibility results for individually rational deterministic OSP mechanisms that never pay bidders \citep{ron24}.

\section{Preliminaries}

\paragraph{Allocation and welfare.}
There are $n$ agents indexed by $[n]=\{1,\ldots,n\}$. Agent $i$ has a private value
$v_i\ge0$. The public feasibility system $\cF\subseteq 2^{[n]}$ is downward-closed, so every subset of a feasible set is feasible.  A mechanism chooses a set $W$ of agents --- the winners --- to serve, and for each agent $i$, charges a {\em signed} payment $p_i$.  Serving $W\in\cF$ and
charging signed payments $p_i$ gives $i$ utility
$v_i\bI[i\in W]-p_i$, where $\bI[\cdot]$ is the indicator. In particular,
a payment to an agent (i.e., a negative $p_i$) enters their utility positively.
For a weight vector $z \in \bR_+^n$, write $z(S)=\sum_{i\in S}z_i$, and
let $z_S$ be $z$ restricted to $S$, i.e., $(z_S)_i=z_i\bI[i\in S]$ for each $i$. With $v$ being the vector of values and $W$ being the set of winners, welfare and its first-best benchmark are
\[
    \wel=v(W),\qquad \opt(v)=\max_{S\in\cF}v(S).
\]

\paragraph{Approximation ratio.}
We generally write $\alpha\ge1$ for an approximation ratio.
A prior-free mechanism of factor $\alpha$ uses no distributional information
and satisfies $\alpha\bE[\wel]\ge\opt(v)$ for every $v$, with the
expectation over its internal randomness. In the Bayesian setting we compare
$\bE[\wel]$ with $\bE[\opt(v)]$, also averaging over the values, whose joint
distribution the mechanism may know. We generally use base-two logarithms and, as in
the overview, $\gap(n)=\log\log n/\log\log\log n$ for sufficiently large $n$.

\paragraph{Obvious strategyproofness.}
We define OSP in a semi-formal way, since (1) its full definition requires heavy notational machinery, and (2) technically we only refer to the definition in straightforward ways.
Think of a deterministic mechanism as a game tree with perfect recall and all simultaneous moves serialized. At each decision, an agent
chooses an action. The histories they cannot distinguish at that decision
form an information set.
Each possible value $v_i$ induces a prescribed strategy for the agent $i$, and prescribed play terminates with an allocation $W$ and payments $\{p_i\}_i$.

We use the following part of the extensive-form definition of \citet{li17}.
At an information set where a deviation can first depart from the prescribed
strategy, the worst utility from continuing with the prescription must be at
least the best utility from the deviation. The comparison ranges over compatible
histories and continuations, allowing different behavior of the other agents on
the two sides. In particular, one can compare two continuations of the very
same history. A deviation may imitate the entire subsequent strategy of another
value. This formulation suffices for our purposes and avoids the additional machinery of
the general definition. We verify the comparison against arbitrary continuations
in the construction and use only prescribed continuations and imitations for
the impossibility result.

The above defines deterministic OSP mechanisms, and randomized OSP mechanisms are distributions over deterministic ones.
For our upper bound mechanisms, note that an agent whose service
and payment are already fixed can be asked to report their value. Truthful
reporting is obviously dominant because every report gives them the same utility.

\section{Upper Bound}\label{sec:upper}

The section is devoted to the following upper bound.

\begin{theorem}\label{thm:upper}
For every sufficiently large $n$ and every downward-closed feasibility
system on $[n]$, there is a prior-free randomized OSP mechanism with signed
payments such that, for every $v\in\bR_+^n$,
\[
                   \opt(v)\le O(\gap(n))\,\bE[\wel].
\]
The mechanism is ex post individually rational, i.e., no agent possibly receives a negative utility under prescribed play.
\end{theorem}

The proof occupies the following subsections. We first discuss standard reductions that allow us to assume a known finite grid of values.
Then we present the ascending and descending branches, and combine their welfare guarantees.
The last subsection supplies one particularly technical argument used in the descending guarantee.

\subsection{Standard Reductions}\label{sec:reductions}

We first recall the folklore fact that it suffices to consider the case where the value space is known to be $\cV =\{1,2,4,\ldots,2^\ell\}$, where $\ell=\lceil\log n\rceil$.
More precisely, we consider mechanisms that interact with agents only in the following ways. A mechanism
may directly learn an agent's value after fixing the agent's outcome.
Otherwise, for each agent it uses one of the following two forms of offer, at prices from $\cV$.
\begin{itemize}
\item A single price gives the agent the option to be considered for service
at that price. Rejection irrevocably excludes the agent. A winner pays the offered price and everyone else pays zero.
\item A decreasing sequence of compensations lets the agent accept service
for free at any offer. Acceptance guarantees service. If they never accept,
they receive the last compensation offered, or zero in the absence of offers.
\end{itemize}
Essentially, each agent faces either an ascending price or a descending compensation.
In either case the prescription is to accept at prices at most the value.
These rules specify the interface needed for rescaling. In particular we will
rescale the actual offers and transfers as well as the values used in the
computation.

\begin{lemma}[Reduction to a discrete value space]\label{lem:grid}
Suppose that for every downward-closed feasibility system on $[n]$ there is a
prior-free mechanism with approximation ratio $\alpha$ on $\cV^n$ using the offers above. Then the unrestricted problem with arbitrary nonnegative values admits a prior-free OSP mechanism of factor $32\alpha$.
\end{lemma}

\begin{proof}
Call an agent \emph{eligible} if their singleton is feasible. Ignore all
other agents. If at most one agent remains,
serve them for free if present. Otherwise fix a priority order for breaking
value ties. Sample each remaining agent independently with probability $1/2$,
permanently exclude those sampled at payment zero, and ask them for their values.
If the sample is empty, stop with no service.

\emph{Notation for the two scales.} Write $H$ for the highest value among
eligible agents and $h$ for the highest \emph{sampled} value. The distinction
matters because only $h$ is known. For the analysis, rank the eligible
agents by decreasing value, breaking ties by the fixed priority. Draw the
choice between the two procedures below independently of the sample.

\emph{Capturing the largest value, with probability $3/4$.}
Announce $h$ and the identity of the highest-ranked sampled agent.
Offer service at price $h$ to the unsampled agents in public order until
someone accepts. Prescribe acceptance above $h$ and rejection below $h$.
At equality prescribe acceptance precisely for agents with higher priority
than the announced agent. This tie rule
is obviously dominant since both choices give zero utility at equality.
All other agents pay zero. With probability $1/4$ the first agent in the
value ranking is unsampled and the second sampled. Then only the first will
accept. Conditional on choosing this procedure, its expected welfare is
at least $H/4$, counting an empty sample as zero.

\emph{Using the discrete value space, with probability $1/4$.}
If $h=0$, stop with no service. Otherwise rescale so that $h$ corresponds to $2^\ell$.
\emph{To translate between units, let $c=h/2^\ell$ be the value of one
rescaled unit and $\widehat v_i$ the value in $\cV$ used by the mechanism.} Set
\[
       \widehat v_i=\max\bigl(\{1\}\cup\{t\in\cV:ct\le v_i\}\bigr).
\]
Restrict $\cF$ to feasible sets consisting only of eligible, unsampled
agents. This is still a downward-closed feasibility system on $[n]$.
Simulate the other agents internally at value $1$, since the restricted
feasibility system excludes them.

There is no need to ask potential winners for $\widehat v_i$. For an
offer $t\in\cV$ with $t>1$, offer $ct$ in the original units. For $t=1$,
offer \emph{zero}. The latter
choice implements the lower truncation in the definition of $\widehat v_i$,
even for $v_i=0$. For each $t$ the prescribed answer is now acceptance
exactly when $\widehat v_i\ge t$. Compute every decision using prices in $\cV$
and settle payments and compensations at the corresponding prices in the original units.
For an agent whose outcome is fixed, convert their report directly.
This simulation is defined even when $h<H$.

To verify OSP, rejection of a single posted price gives zero and acceptance
gives either zero or the value minus the price. For descending offers, accepting
gives the value for sure. At an affordable offer, rejecting can give at most
the value, since later compensations are weakly smaller. At an unaffordable
offer, following the prescription after rejecting gives either service or a
last rejected compensation above the value. Both give at least as much as
accepting now. These comparisons also establish OSP of the offers on the
discrete value space $\cV$. The sampling and the choice of procedure are independent of
reports, and all sampled agents are indifferent over reports.

\emph{Accounting for the two procedures.}
When using $\cV$, condition on the first agent in the value ranking
being sampled. This has probability $1/2$ and gives $h=H$. We can assume
$H>0$ since otherwise the claim is immediate. The other sampling coins
remain independent. Restrict a fixed optimal set to the unsampled agents.
Its expected value is at least $(\opt(v)-H)/2$ by linearity and downward
closure. For each remaining agent,
\[
                    v_i/2\le c\widehat v_i\le v_i+c .
\]
The first inequality follows by rounding down between successive powers
of two, and the second accounts for values below $c$. Thus the first-best welfare for the rescaled values,
in the original units, is at least half the first-best welfare on the remaining agents.
Converting the welfare of any chosen set back to true values loses at most
$nc\le H$. Applying the factor $\alpha$ guarantee for each sample, the
conditional expected welfare is at least $(\opt(v)-H)/(4\alpha)-H$.
On the complementary event welfare is nonnegative. Combining the independent
choice of procedure with the sampling probabilities gives
\[
 \bE[\wel]\ \ge\
    \frac34\frac H4+\frac14\frac12
        \left(\frac{\opt(v)-H}{4\alpha}-H\right)
    \ \ge\ \frac{\opt(v)}{32\alpha}. \qedhere
\]
\end{proof}

For the rest of this section all values and prices lie in the discrete
value space $\cV=\{1,2,4,\ldots,2^\ell\}$ and $\ell=\lceil\log n\rceil$.

\subsection{Ascending Branch}\label{sec:ascending}

Now we describe the ascending branch, which is a fairly standard clock auction mechanism.
We state the complete mechanism nonetheless to be self-contained.
The mechanism offers one uniformly random price to each agent and optimizes among accepting ones.
It captures in expectation the ``sparsified'' first-best welfare, when every agent is kept independently with probability $1 / |\cV| = \Theta(1  / \log n)$.

\begin{algorithm}[H]
\caption{Ascending branch}\label{alg:up}
\DontPrintSemicolon
\KwIn{The public feasibility system $\cF$ and discrete value space $\cV$.}
\For{each agent $i$ in index order}{
Draw a price $q_i$ uniformly from $\cV$, independently across agents.\;
Ask $i$ whether to accept at $q_i$. Prescribe acceptance iff
$v_i$ is at least the price.\;
}
Among feasible subsets of accepting agents $A$, choose one maximizing the sum of
accepted prices, i.e., $W \in \argmax_{S \in \cF:\, S \subseteq A} q(S)$.\;
Serve that set and charge each winner their accepted price.  All other agents pay $0$.\;
\end{algorithm}

Note that Algorithm~\ref{alg:up} does not serve all remaining agents at the end.
This is a minor conventional difference: one could instead raise the unserved agents' prices beyond $2^\ell$ and force them to quit.

\begin{lemma}\label{lem:up}
Algorithm~\ref{alg:up} is OSP. If $S$ includes each agent independently
with probability at most $1/(\ell+1)$, its welfare satisfies
\[
                   \bE[\wel]\ge \bE[\opt(v_S)] .
\]
\end{lemma}
\begin{proof}
Each agent faces a single price as in Lemma~\ref{lem:grid}.
Consider the agents whose offered prices equal their values. They all accept and
form an independent sample of rate $1/(\ell+1)$. A feasible set maximizing
their total value is available to the algorithm, since any other agents
can be removed by downward closure. Its value equals the sum of its accepted prices.
The chosen set has at least as large a sum of accepted prices, and each winner's
value covers their price. Independently retaining each agent whose
offered price equals their value with the appropriate probability gives
a set distributed as $S$ and can only lower the optimum.
\end{proof}

\subsection{Descending Branch}\label{sec:descending}

Now we describe the descending branch, which is the workhorse of the complete mechanism.
For modularity, we first present its interface as a blackbox.
The welfare guarantee presented later also involves only this interface.

\paragraph{Inputs and roles.}
Fix a set $B$ of background agents and a nonnegative background weight vector $w$ supported on $B$.
Background agents are excluded at payment zero. Choose
\[
     0<a\le 1/8,\qquad 0\le\rin\le a,\qquad
     b\ge2\text{ an integer},\qquad \rout=a^b .
\]
Each active agent in $[n]\setminus B$ is assigned independently to the
market set $M$, input set $\Sin$, or output set $\Sout$ with probabilities
proportional to $1,\rin,\rout$, respectively. The input and output rates are relative to
the market. The roles may be generated exogenously provided they have this
conditional distribution given $B$ and $w$. Only market agents can be served.
Agents in $\Sin\cup\Sout$ are excluded at payment zero and report their values.

\paragraph{Visits and tests.}
We scan the prices in $\cV$ in descending order. At each price we visit
every market agent who has yet to accept an offer. A visit determines
whether to offer free service in exchange for forgoing compensation at
that price. For sampled agents $i\in\Sin\cup\Sout$ the offer is hypothetical,
and each is visited just once, at their \emph{visit price} $u_i$.
For $i\in\Sin$ set $u_i=v_i$. For $i\in\Sout$ start at $u_i=v_i$ and,
while $u_i>1$, flip a fair coin. On heads stop and on tails halve $u_i$.
Each $t\in\cV$ with $t\le v_i$ then satisfies
\begin{equation}\label{eq:visit}
       \Pr[u_i=t\mid i\in\Sout]\ge \frac{t}{2v_i}.
\end{equation}
Indeed the probability of reaching $t$ is $t/v_i$ and the stopping probability
there is at least $1/2$. A market agent may first get an affordable offer
well below their value. Randomizing the visit price of an agent in $\Sout$
allows a visit at every price at which a market agent of the same value could accept.

Let $W$ be the set of agents served so far. For a weight vector $z$ and feasible set $S\in\cF$ put
\[
        \opt(z\mid S)=\max_{T\in\cF:\,S\subseteq T} z(T).
\]
We maintain two running weight vectors, initially $x=w+v_\Sin$ and
$y=w+(b+2)v_\Sout$ (recall that $v_\Sin$ and $v_\Sout$ are $v$ restricted to $\Sin$ and $\Sout$, respectively). Both retain the fixed weights $w$ on $B$ throughout
the scan. At each visit we perform two tests. The input test uses the
maximum weight $\opt(x\mid W)$ subject to serving $W$, and the output
test uses the unrestricted maximum $\opt(y)$.
When visiting agent $i$ at price $q$, first set $x_i=y_i=0$. With $\be_i$ the
$i$th unit vector, compute
\begin{equation}\label{eq:tests}
 \begin{aligned}
 c_i^\tin  &=\bI[\opt(x+q\be_i\mid W)>\opt(x\mid W)],\\
 c_i^\tout &=\bI[\opt(y+(b+1)q\be_i)>\opt(y)].
 \end{aligned}
\end{equation}
A test passes when its indicator is one. A market agent receives an offer
at a visit exactly when both tests pass. For a sampled agent the tests
happen at their unique visit.
The following observation will be useful later: if the input test passes, requiring service to $i$ in addition to $W$ reduces the maximum weight under $x$ by less than $q$.

When an input agent fails the output test, we may \emph{mark} them by
permanently setting $x_i=y_i=(b+1)q$. Since the output test failed at
this same weight, marking cannot raise the output optimum $\opt(y)$. When the input test passes, the same change
raises the input optimum $\opt(x \mid W)$ by at least $bq$.

\begin{algorithm}[H]
\caption{Descending branch}\label{alg:down}
\DontPrintSemicolon
\KwIn{$\cF,\cV$, background $B,w$, rates $\rin,\rout=a^b$ and parameters $a,b$ as above.}
Use the exogenously generated roles $M,\Sin,\Sout$ or draw them independently in
proportions $1:\rin:\rout$ on $[n]\setminus B$.\;
Exclude $B\cup\Sin\cup\Sout$ at payment zero. Obtain the values of
$\Sin\cup\Sout$ if not already reported.\;
Set $u_i=v_i$ on $\Sin$. On $\Sout$ independently halve from $v_i$ on
each tails until the first heads or price $1$, as above.\;
Set $W=\varnothing$, $x=w+v_\Sin$, $y=w+(b+2)v_\Sout$.\;
\For{$q=2^\ell,2^{\ell-1},\ldots,1$}{
  \For{each $i$ in $(M\setminus W)\cup\{i\in\Sin\cup\Sout:u_i=q\}$ in index order}{
    Set $x_i=y_i=0$ and compute both tests in \eqref{eq:tests}.\;
    \If{$i\in M$ and both tests pass}{
       Offer free service against compensation $q$. Prescribe acceptance
       iff $v_i\ge q$.\;
       On acceptance add $i$ to $W$. On rejection replace their previous
       compensation by $q$.\;
    }
    \If{$i\in\Sin$ and $c_i^\tout=0$}{
       Mark $i$ if $c_i^\tin=1$, and otherwise mark them with independent
       probability $\rout$.\;
       If marked, set $x_i=y_i=(b+1)q$.\;
    }
    An agent in $\Sout$ requires no action after the tests.\;
  }
}
Serve $W$ for free. Compensate each agent in $M\setminus W$ at their
latest offer, or at zero if they received no offer.\;
\end{algorithm}

\begin{lemma}[Descending guarantee]\label{lem:down}
Algorithm~\ref{alg:down} is feasible and OSP. With
$\wel=\wel(B,w,\rin,\rout=a^b)=v(W)$ for the final $W$, it satisfies
\begin{equation}\label{eq:down}
 (b+2)\bE[\wel]\ \ge\
 \bE[\opt(w+v_\Sin)]-\bE[\opt(w+(b+2)v_\Sout)] .
\end{equation}
The expectations include the assignment of the roles conditional on the
fixed background.
\end{lemma}

\begin{proof}
Initially $W$ is feasible. If the input test passes, any set attaining the
improved optimum contains $W\cup\{i\}$. Downward closure proves feasibility
after acceptance. The offers to a market agent decrease and end upon acceptance.
The utility comparison in Lemma~\ref{lem:grid} therefore applies at every
offer. Sampled agents report only after exclusion. This proves OSP.

There are three steps to the welfare proof. First, express the difference
on the right of \eqref{eq:down} as the initial value of a potential. Second,
bound its decrease by the welfare of the descending branch plus a loss
from the input and output sets. Third, compare this loss to welfare in expectation. We isolate the
third step so that the two branches can be combined using just their guarantees.

\paragraph{Initialization.}
We want a potential whose initial value is the difference of the two
optima in \eqref{eq:down} and whose final value is nonpositive. The first optimum must include the agents
served so far, while the second is unrestricted. Accordingly put
\[
             \Phi=\opt(x\mid W)-\opt(y).
\]
Initially $W=\varnothing$, so
$\Phi_{\mathrm{init}}=\opt(w+v_\Sin)-\opt(w+(b+2)v_\Sout)$.
At termination each sampled agent has weight zero or the same
marked weight in both vectors. All other entries agree throughout. Hence
$\Phi_{\mathrm{term}}=\opt(x\mid W)-\opt(x)\le0$. Even if the initial
difference is negative, it is at most the total decrease.

\paragraph{Conversion.}
At a market acceptance we can charge the decrease to the winner. The only
other positive charge will be the value of an input agent who passes both
tests. Two kinds of visits to sampled agents partly offset this charge. To record all
three contributions define the loss
\begin{equation}\label{eq:loss}
 \Delta=
  \sum_{\substack{i\in\Sin\\c_i^\tin=c_i^\tout=1}}v_i
 -b\!\!\sum_{\substack{i\in\Sin\\c_i^\tin=1,\,c_i^\tout=0}}v_i
 -\sum_{\substack{i\in\Sout\\c_i^\tout=1}}u_i .
\end{equation}
We check the decrease of $\Phi$, i.e., its value before a visit minus its
value after the visit, separately for the three roles. In these calculations
$x,y$ denote the weights just after erasing the visited entries.

\begin{itemize}
\item \emph{Market.} Without acceptance there is no change. Upon acceptance,
a maximizer for $\opt(x+q\be_i\mid W)$ contains $i$. Removing its extra
weight gives
\[
    \opt(x\mid W\cup\{i\})\ \ge\
    \opt(x+q\be_i\mid W)-q\ >\ \opt(x\mid W)-q .
\]
The second optimum is unchanged, so the decrease is at most $q\le v_i$.

\item \emph{Input.} Here $q=v_i$ and the old input optimum was
$\opt(x+q\be_i\mid W)$. If $c_i^\tout=1$, there is no mark. Erasure costs
at most $q$, and costs zero when $c_i^\tin=0$.
If $c_i^\tout=0$, a mark cannot increase the output optimum by the very
definition of that test. When $c_i^\tin=1$ the mark is certain. An old
input maximizer contains $i$, so raising their weight from $q$ to $(b+1)q$
increases its value by $bq$. The decrease of $\Phi$ is at most $-bq$.
When both tests fail, erasure costs zero and either outcome of the marking
coin can only increase $\Phi$.

\item \emph{Output.} Only the second optimum can change. Erasing a
nonnegative weight weakly decreases it. If $c_i^\tout=1$, a maximizing set
at weight $(b+1)u_i$ contains $i$ and beats $\opt(y)$. At the pre-erasure
weight $(b+2)v_i$ that same set gains a further
$(b+2)v_i-(b+1)u_i\ge u_i$. Thus the decrease of $\Phi$ is at most $-u_i$
when the test passes. This explains the extra unit in the initial multiplier
$b+2$.
\end{itemize}
Each winner accepts once. Summing the bounds gives the pointwise inequality
\[
       \Phi_{\mathrm{init}}
       \le\Phi_{\mathrm{init}}-\Phi_{\mathrm{term}}
       \le\wel+\Delta .
\]

\paragraph{Adaptive comparison.}
It remains to show that $\wel$ in expectation is not too much smaller than $\Delta$.
This is a particularly technical argument, and we defer it to the later Section~\ref{sec:comparison}.
There, we state and prove Lemma~\ref{lem:adaptive}, which gives
\[
                    \bE[\Delta]\le(b+1)\bE[\wel].
\]
Taking expectations in the preceding pointwise bound proves \eqref{eq:down}.
\end{proof}

\subsection{Complete Mechanism}\label{sec:mix}

Now we are ready to state the complete mechanism, which randomizes between the ascending branch and different instantiations of the descending branch with non-uniform probabilities.
Recall that $\ell+1$ is the size of the discrete value space $\cV$.
Choose $m$ to be the least integer at least $8$ with $m^m\ge\ell+1$.
For large $n$, minimality of $m$ gives
\[
    (m-1)\log(m-1)<\log(\ell+1)\le m\log m .
\]
Thus $m=\Theta(\gap(n))$.
For the base $a$ in the output rate $\rout = a^b$ of all instantiations of the descending primitive, we use $a=1/m$, together with the exponent $b$ set to either $2$ or $m$.
This ensures $a\le1/8$, as required by the descending primitive, and makes the final output rate $1/m^m$ of the big sieve small enough for the ascending guarantee.

As discussed in the technical overview, there are two kinds of instantiations of the descending primitive: parallel small sieves and one big sieve.
Since $a=1/m$, the input rate of any one instantiation is at most $1/m$, so intuitively, we need $m$ parallel small sieves to take as input (almost) all sampled agents.
We therefore split most of the sample into $m$ slices.
Each slice corresponds to a \emph{small sieve} with $b=2$ and output rate $\rout = 1/m^2$.
Together their output sets have rate $1/m$ relative to the same market (specified later).
The \emph{big sieve} takes their union as its input set and uses $b=m$ to reach output rate $\rout = 1/m^m$.
We combine the guarantees of all the sieves as if they were run simultaneously, although the descending branch runs only one of them.

In every possible instantiation of the descending branch, the market set $M$ consists of the unsampled agents.
Each agent is sampled independently with probability $1/2$.
The sampled agents are partitioned into $S_0,S_1,S_2$ in decreasing order of
density: $1-1/m-1/m^m$, $1/m$, and $1/m^m$.
A slice label $s_i\in[m]$ for each $i\in S_0\cup S_1$ gives $S_{0,j}=\{i\in S_0:s_i=j\}$ and likewise $S_{1,j}$.
Subscripts $>j$ and $<j$ take unions of slices on the indicated side of $j$, e.g., $S_{0, > j} = \bigcup_{j' > j} S_{0, j'}$.
For the small sieve at slice $j$, recall that background agents are excluded and carry fixed weights as part of the input to the descending primitive.
Use
\[
 B_j=[n]\setminus(M\cup S_{0,j}\cup S_{1,j}),\qquad
 w_j=v_{S_{0,>j}}+4v_{S_{1,<j}} .
\]
The factor $4$ corresponds to $b+2$ for a small sieve where $b = 2$.
The background weight vector $w_j$ (we abuse notation here and let $w_j$ refer to the weight {\em vector} of slice $j$, rather than the $j$-th coordinate of $w$; the same convention applies whenever we use $j$ instead of $i$ in the subscript) keeps all later inputs at their original values and all earlier outputs at four times their values, so the guarantees of consecutive small sieves telescope.

\begin{algorithm}[H]
\caption{Complete mechanism on the discrete value space $\cV$}\label{alg:mix}
\DontPrintSemicolon
\KwIn{The public feasibility system $\cF$, value space $\cV$, and $m$ as above.}
With probability $1/3$ each, choose the ascending branch, a small
sieve, or the big sieve.\;
\If{the choice is ascending}{
    Run Algorithm~\ref{alg:up} and stop.\;
}
Sample each agent independently with probability $1/2$. Exclude the sample
at payment zero and learn its values. Let $M$ be the complement.\;
Independently assign each sampled agent to $S_0,S_1,S_2$ with respective
probabilities $1-1/m-1/m^m,\ 1/m,\ 1/m^m$. Set $a=1/m$.\;
\eIf{a small sieve was chosen}{
    Give agents of $S_0\cup S_1$ independent uniform slice labels in $[m]$
    and choose $j$ independently and uniformly from $[m]$.\;
    Run Algorithm~\ref{alg:down} with $B_j,w_j$, market $M$,
    $\Sin=S_{0,j}$, $\Sout=S_{1,j}$, $\rin=(1-1/m-1/m^m)/m$, $b=2$
    and $\rout=a^b = (1/m)^2$.\;
}{
    Run Algorithm~\ref{alg:down} with $B=[n]\setminus(M\cup S_1\cup S_2)$,
    $w=0$, market $M$, $\Sin=S_1$, $\Sout=S_2$, $\rin=a$, $b=m$
    and $\rout=a^b = (1/m)^m$.\;
}
Use the service and transfers of the selected algorithm.\;
\end{algorithm}

\begin{proof}[Proof of Theorem~\ref{thm:upper} (given the adaptive comparison in Section~\ref{sec:comparison})]
The choices of branch, sample and labels are independent of values.
The descending primitive reuses the sampled agents' reports, all obtained after exclusion.
The two algorithms therefore give OSP and use the offers required in
Lemma~\ref{lem:grid}.
In both branches and in this reduction, only winners can be charged a
positive amount, and they pay only a price they accepted. Under prescribed
play, this price never exceeds their value, even after rescaling. Thus
every agent has nonnegative utility for every realization of the randomness.

\emph{Notation for averaging.} To distinguish the welfare conditional on
each of the three choices, use subscripts $\mathrm{asc}$, $\mathrm{small}$
and $\mathrm{big}$ on $\wel$. In particular $\wel_{\mathrm{small}}$
includes the uniform choice of slice.

Fix a slice $j$ for the small sieve. Condition on $B_j$ and the full sample labels
of agents in $B_j$ only. This fixes $w_j$. For each of the other agents
the three remaining possibilities had unconditional probabilities
\[
      \frac12,\qquad \frac{1-1/m-1/m^m}{2m},\qquad \frac1{2m^2}.
\]
Conditioning simply renormalizes this list independently for each agent.
The input and output rates are precisely those of the small sieve. In particular
we have not conditioned on the identities in $M$. Apply \eqref{eq:down} from Lemma~\ref{lem:down} and average over the background. Summing over slices yields
\begin{align*}
 4m\bE[\wel_{\mathrm{small}}]
 &\ge \sum_{j=1}^m
 \left(\bE[\opt(w_j+v_{S_{0,j}})]
       -\bE[\opt(w_j+4v_{S_{1,j}})]\right)\\
 &=\bE[\opt(v_{S_0})]-4\bE[\opt(v_{S_1})].
\end{align*}
Indeed, for $j<m$ the second weight vector at $j$ equals the first at
$j+1$. The endpoints are $v_{S_0}$ and $4v_{S_1}$, and $\opt$ is homogeneous.
The factor $m$ on the left accounts for running just one slice out of $m$.

For the big sieve the original probabilities are $1/2$, $1/(2m)$ and
$1/(2m^m)$. The same conditioning argument gives
\[
 (m+2)\bE[\wel_{\mathrm{big}}]\ge
       \bE[\opt(v_{S_1})]-(m+2)\bE[\opt(v_{S_2})].
\]
Recall that the ascending branch competes with the optimum on an independent
sample of density at most $1/(\ell+1)$. The inclusion probability in $S_2$ is $1/(2m^m)\le1/(\ell+1)$ independently
across agents. Thus Lemma~\ref{lem:up} gives
$\bE[\opt(v_{S_2})]\le\bE[\wel_{\mathrm{asc}}]$.
At the other end, each member of a fixed optimal set belongs to $S_0$
with probability $(1-1/m-1/m^m)/2\ge1/3$, which gives a sparsified feasible set of value at least $\opt(v) / 3$ in expectation.
Substitution now gives
\begin{align*}
 \tfrac13\opt(v)&\le \bE[\opt(v_{S_0})]\\
 & \le 4m\bE[\wel_{\mathrm{small}}] + 4 \bE[\opt(v_{S_1})] \\
 &\le 4m\bE[\wel_{\mathrm{small}}]
       +4(m+2)\bigl(\bE[\wel_{\mathrm{big}}]+\bE[\wel_{\mathrm{asc}}]\bigr)\\
 &\le 12(m+2)\bE[\wel].
\end{align*}
The approximation ratio on $\cV$ is at most $36(m+2)$. Lemma~\ref{lem:grid} and
$m=\Theta(\gap(n))$ prove the theorem.
\end{proof}

\subsection{Adaptive Comparison}\label{sec:comparison}

We now deal with the final missing piece from the proof of Lemma~\ref{lem:down}: adaptive comparison.

\paragraph{The descending mechanism reviewed.}
We first review the descending branch mechanism referred to in the argument.
Fix $v_i\in\cV=\{1,2,4,\ldots,2^\ell\}$, where only powers
of two occur, a nonempty downward-closed feasibility system $\cF$, a background set $B$,
and a background weight vector $w\ge0$ supported on $B$. Recall that for a vector $z$, $z_S$ keeps just the entries in $S$, and $\opt(z\mid W)$ maximizes the sum of weights over
feasible supersets of $W$. Without $W$, the maximum is unrestricted in $\opt(z)$.
Independently assign each agent outside $B$ to $M,\Sin,\Sout$ in proportions
$1,\rin,\rout$, where $0\le\rin\le a\le 1/8$, $a>0$, and $\rout=a^b$
for an integer $b\ge2$. For $i\in\Sin$ the visit price is $u_i=v_i$.
For each $i\in\Sout$, draw $u_i$ independently from the prices in $\cV$
at most $v_i$, using a distribution depending only on their value.

\emph{Notation for visit probabilities.} We need the probability at each
individual price to compare it to an acceptance at that price. Write
$\pi_i(t)=\Pr[u_i=t\mid i\in\Sout]$. We use only
$\pi_i(t)\ge t/(2v_i)$ for $t\in\cV$ with $t\le v_i$, as guaranteed by
the fair-coin rule in \eqref{eq:visit}.

Initialize the set of winners $W=\varnothing$ and the running weight vectors
$x=w+v_\Sin$, $y=w+(b+2)v_\Sout$.
Scan prices in descending order, in index order within a price. At price $q$,
visit all agents in $M\setminus W$ and each $i\in\Sin\cup\Sout$ with $u_i=q$.
When visiting $i$ at $q$, set $x_i=y_i=0$ and perform the two tests
\[
 c_i^\tin=\bI[\opt(x+q\be_i\mid W)>\opt(x\mid W)],\qquad
 c_i^\tout=\bI[\opt(y+(b+1)q\be_i)>\opt(y)]
\]
with $\be_i$ the unit vector at $i$. A market agent joins $W$ exactly
when both tests pass and $v_i\ge q$. For $i\in\Sin$, mark $i$ deterministically
if $(c_i^\tin,c_i^\tout)=(1,0)$, independently with probability $\rout$
if both tests fail, and never otherwise. A mark sets $x_i=y_i=(b+1)v_i$ permanently. Output agents leave
both entries at zero. For sampled agents the test results refer to their unique visits.
The main claim of this subsection is the following.

\begin{lemma}[Adaptive comparison]\label{lem:adaptive}
Let $W$ now denote the final winners, $\wel=v(W)$, and let the loss be
\[
 \Delta=
 \sum_{\substack{i\in\Sin\\c_i^\tin=c_i^\tout=1}}v_i
 -b\!\!\sum_{\substack{i\in\Sin\\c_i^\tin=1,\,c_i^\tout=0}}v_i
 -\sum_{\substack{i\in\Sout\\c_i^\tout=1}}u_i .
\]
Then $\bE[\Delta]\le(b+1)\bE[\wel]$.
\end{lemma}

The rest of the subsection is devoted to the proof of this lemma.

\paragraph{Counting visits before restoring their prices.}
For $i\in W$, let $q_i$ denote the price at acceptance in this subsection.
For each $t\in\cV$ with $t\le v_i$ put $r_i(t)=(b+1)v_i/t$.
A winner $i$ counts more in $r_i(q_i)$ when they accept at a lower price $q_i$, so that multiplying the count $r_i(q_i)$ by the acceptance price $q_i$ always gives $(b+1)v_i$.

The prefix through $2^j$, for $0\le j\le\ell$, includes all visits at
prices at least $2^j$, including the whole last price. Write
\[
 \Sin^j=\{i\in\Sin:v_i\ge2^j\},\qquad
 \Sout^j=\{i\in\Sout:u_i\ge2^j\},\qquad
 W^j=\{i\in W:q_i\ge2^j\}.
\]
As in the overview, define
\begin{equation}\label{eq:counts}
 \delta_j=\sum_{i\in\Sin^j} c_i^\tin c_i^\tout
 -b\!\!\sum_{\substack{i\in\Sin^j\\c_i^\tin=1,\,c_i^\tout=0}}1
 -\sum_{i\in\Sout^j}c_i^\tout-\sum_{i\in W^j}r_i(q_i).
\end{equation}
An event (a visit, an acceptance, etc.) at $2^k$ occurs in precisely the prefixes indexed by $0,\ldots,k$.
Since $1+\sum_{j=1}^k2^{j-1}=2^k$, we have
\begin{equation}\label{eq:restore}
            \delta_0+\sum_{j=1}^\ell 2^{j-1}\delta_j
                  =\Delta-(b+1)\wel .
\end{equation}
We will prove $\bE[a^{-\delta_j}]\le1$ separately for every $j$. The
exponential turns the sum of contributions into a product, allowing a
separate calculation for each agent. What requires care is that the tests
deciding those contributions are adaptive.

\paragraph{Scripts.}
Fix $j$ and condition on the roles and any output visit prices of all
active agents with $v_i<2^j$. In the prefix, these agents cannot accept
an offer in the market or be visited as sampled agents, but their weights can affect the tests.
The remaining active agents, those with $v_i\ge2^j$, still draw their
roles independently. All probabilities
until the final averaging are conditional on the exposed data described above.

A \emph{script} $s$ records the roles of these remaining agents, every
one of their output visit prices, the marks in the prefix, and the winners
in the prefix with their acceptance prices. Keep even the output prices
below $2^j$, since these agents retain their original weights throughout
the prefix and we want the script to reflect that. Replaying the scan
with the recorded marks determines all tests, hence the value $\delta_j(s)$.
Consider only scripts that can occur.

Write $\Pr_{\mathrm{mech}}[s]$ for the probability of a script in the
mechanism's probability space. In the auxiliary probability space, draw
one symbol $\sigma_i$ for each remaining agent $i$, independently across agents.
All agents use the same finite alphabet $\Sigma$. The distribution of $\sigma_i$ can depend on $v_i$. Associate each
script $s$ with a set $T_s$ of symbol sequences. In probabilities over
sequences, $t$ denotes the random sequence $(\sigma_i)_i$. We need
\begin{equation}\label{eq:pack}
 \Pr_{\mathrm{aux},\,t}[t\in T_s]\ge
       \Pr_{\mathrm{mech}}[s]\,a^{-\delta_j(s)}
 \qquad\text{and}\qquad
 T_s\cap T_{s'}=\varnothing\quad\text{if }s\ne s'.
\end{equation}
The first property gives each script enough probability. The second will
allow us to sum over scripts despite their different histories.

\paragraph{Assigning symbols.}
Here a role's weight is its probability before normalization, so the
market, input and output weights are $1,\rin,\rout$, respectively.
In $a^{-\delta_j}$ the positive term in \eqref{eq:counts} multiplies
the weight of an input agent passing both tests by $1/a$. Their resulting weight $\rin/a \le 1$ fits
within the weight $1$ of a market agent. We want these two roles to be able
to use the same symbol. On the output side, an agent passing the output test
needs just a fraction $a$ of their ordinary weight. The remainder can accommodate
a market winner at that price. The two uses of shared symbols will be
distinguished by reconstructing the tests.

\emph{Notation for the auxiliary experiment.}
To recover the order of visits, we include the price in some symbols.
The common alphabet is
\[
 \Sigma=\{\mathsf{M},\mathsf{mark},\mathsf{in}\}
 \cup\bigcup_{t\in\cV}\{\mathsf{out}_t,\mathsf{win}_t,\mathsf{in}_t\}.
\]
For agent $i$, divide the following weights by $1+\rin+\rout$ to obtain
the symbol probabilities. The last three columns apply for each $t\in\cV$.
The corresponding symbols are called {\em priced}, and the other symbols {\em unpriced}.
Recall that $\pi_i(t)=\Pr[u_i=t\mid i\in\Sout]$, so $\pi_i(t)=0$ for $t>v_i$.
\begin{center}
\renewcommand{\arraystretch}{1.28}
\begin{tabular}{@{}lcccccc@{}}
\toprule
 & $\mathsf{M}$ & $\mathsf{mark}$ & $\mathsf{in}$ &
 $\mathsf{out}_t$ & $\mathsf{win}_t$ & $\mathsf{in}_t$\\
\midrule
Weight & $1$ & $\rin\rout$ & $\rin(1-\rout)$ &
 $\frac14\rout\pi_i(t)$ & $\frac12\rout\pi_i(t)$ & $\frac14\rout\pi_i(t)$\\
\bottomrule
\end{tabular}
\end{center}
The unpriced symbols have total weight $1+\rin$. The priced symbols have
total weight $\rout$ since $\sum_{t\in\cV}\pi_i(t)=1$. Thus the probabilities
sum to one. Each agent's distribution is the same for all scripts.

For a given script $s$, let $\Sigma_{s,i}$ be the set of symbols in the
last column of the following table in the row applying to $i$.
Let $T_s=\prod_i\Sigma_{s,i}$ over the remaining agents.
Pairs in the first column denote $(c_i^\tin,c_i^\tout)$.
The second column gives the factor in the script probability before division by $1+\rin+\rout$.
The third gives the agent's factor in $a^{-\delta_j}$ from \eqref{eq:counts}.
The product of the two quantities in each row is to be compared with the total weight of the corresponding permitted symbols in the table above.
For the table, set $c_i^\tout=0$ for an output agent visited below the cutoff $2^j$,
since such a visit contributes no count.
All references to winning or marking concern the prefix only.
\begin{center}
\small
\renewcommand{\arraystretch}{1.2}
\begin{tabular}{@{}lccc@{}}
\toprule
Event & Weight & Multiplier & Permitted symbols\\
\midrule
Input marked at $(1,0)$ & $\rin$ & $a^b$ & $\mathsf{mark}$\\
Input marked at $(0,0)$ & $\rin\rout$ & $1$ & $\mathsf{mark}$\\
\addlinespace
Output at $t$, $c_i^\tout=0$ & $\rout\pi_i(t)$ & $1$ &
      $\mathsf{out}_t,\ \mathsf{win}_t,\ \mathsf{in}_t$\\
Output at $t$, $c_i^\tout=1$ & $\rout\pi_i(t)$ & $a$ & $\mathsf{out}_t$\\
Market winner at $t$ & $1$ & $a^{r_i(t)}$ & $\mathsf{win}_t$\\
Market agent outside $W^j$ & $1$ & $1$ & $\mathsf{M}$\\
\addlinespace
Unmarked input at $(0,0)$ & $\rin(1-\rout)$ & $1$ & $\mathsf{in}$\\
Unmarked input at $(0,1)$ & $\rin$ & $1$ & $\mathsf{in},\ \mathsf{in}_{v_i}$\\
Unmarked input at $(1,1)$ & $\rin$ & $1/a$ & $\mathsf{M}$\\
\bottomrule
\end{tabular}
\end{center}

\begin{lemma}\label{lem:weight}
Each script satisfies the probability inequality in \eqref{eq:pack}.
\end{lemma}
\begin{proof}
The product of the second column after normalization is exactly
$\Pr_{\mathrm{mech}}[s]$. First multiply the independent role and output
price probabilities. Then follow the prefix in order. Only a visit at
which the marking coin is used entails a further random choice. On a
genuine script each such outcome is specified and all other steps are
determined. This justifies the product by conditional probabilities,
without assuming independence of the tests.

We check that the sum of the weights of the permitted symbols in each row
covers the product of its second and third entries. Both marks cost $\rin\rout$
since $a^b=\rout$. For an output at $t$ with $c_i^\tout=0$, all three
symbols at $t$ are permitted. With $c_i^\tout=1$, $\mathsf{out}_t$ alone
suffices because $a\le1/4$. The unmarked $(1,1)$ input fits $\mathsf{M}$
because $\rin\le a$. At $(0,1)$ the weight of $\mathsf{in}$ falls short
by $\rin\rout$. The additional symbol $\mathsf{in}_{v_i}$ supplies
$\rout\pi_i(v_i)/4\ge\rout/8\ge\rin\rout$.

For a winner, \emph{write $h=v_i/t$ locally to measure how far the accepted
price lies below the winner's value}. It is a positive integer and $h\le 2^{h-1}$ by induction.
Using $a^{b+1}\le1/2$ and the visit probability bound, we get
\[
 a^{r_i(t)}
   =a\rout\,(a^{b+1})^{h-1}
   \le \frac{a\rout}{h}
   \le \frac{\rout}{8h}
   \le \tfrac12\rout\pi_i(t).
\]
The remaining rows have equality. Divide both sides of each row comparison
by $1+\rin+\rout$ and multiply over agents. By independence of the symbols,
\[
 \Pr_{\mathrm{aux},\,t}[t\in T_s]
 =\prod_i\Pr_{\mathrm{aux}}[\sigma_i\in\Sigma_{s,i}]
 \ge \Pr_{\mathrm{mech}}[s]\,a^{-\delta_j(s)} . \qedhere
\]
\end{proof}

\begin{lemma}\label{lem:decode}
No symbol sequence represents two distinct scripts.
\end{lemma}
\begin{proof}
Consider a sequence representing some script.
The symbol $\mathsf{mark}$ identifies all marked agents
and their visits at $v_i$. This fixes what each mark writes in both vectors
before we know whether the mark was forced. The symbols with two interpretations
are resolved in two passes, each in reverse order of the relevant visits.

\emph{First pass, recovering output visits and acceptances.}
Process the priced symbols from low to high, breaking ties in reverse index
order. Every priced symbol below $2^j$ represents an output. At a symbol
with price $t\ge2^j$ consider the visit $(t,i)$. In every possible
interpretation of this symbol there is a visit at this price. Just after
erasure the output vector consists of
\begin{itemize}
\item the background $w$,
\item weight $(b+1)v_{i'}$ for each input agent $i'$ marked
      \emph{earlier} in the forward scan, and
\item weight $(b+2)v_{i'}$ for each output agent $i'$ visited
      \emph{later} in that scan.
\end{itemize}
The first two parts are known. Every later output has already been
identified in this pass or belongs to the initially exposed data.
This includes outputs whose visits lie beyond the end of the prefix.
The output test ignores $W$, so we can compute $c_i^\tout$. If it is zero,
all three priced symbols mean output. If it is one, $\mathsf{out}_t$ means
output, $\mathsf{win}_t$ means a market acceptance at $t$, and
$\mathsf{in}_t$ means an unmarked input visited at $t=v_i$.
This proves the induction for the pass, and recovers the entire sequence
of winners and their accepted prices in the prefix.

\emph{Second pass, recovering the remaining input agents.}
The plain $\mathsf{in}$ symbol identifies an unmarked input. Only the
$\mathsf{M}$ symbols remain ambiguous. Examine these in reverse order
of the visits $(v_i,i)$, again reversing index ties. Such an agent is either
an input agent or a market agent unserved in the prefix. In both cases they
are visited at $v_i$. The set $W$ of winners so far and the weight vector $y$ at that visit
are now known. Just after erasure the weight vector $x$ consists of $w$,
weight $(b+1)v_{i'}$ for each earlier mark, and weight $v_{i'}$ for
each later input. The latter agents are known by reverse induction or
from the initial exposure. A later mark still carries its original input
weight at this point.

We can thus evaluate both tests. If they pass, a market agent would have
accepted at $v_i$, contradicting the absence of a prefix acceptance in this
row. The symbol must encode a $(1,1)$ input. If either fails, only the
market row permits this symbol. This determines every role. Forward replay
now identifies all the coin decisions used, completing the recovery of $s$.
\end{proof}

\begin{proof}[Proof of Lemma~\ref{lem:adaptive}]
Conditionally on the exposed data, Lemmas~\ref{lem:weight}
and~\ref{lem:decode} give
\[
 \bE_{\mathrm{mech}}[a^{-\delta_j}]
   =\sum_s\Pr_{\mathrm{mech}}[s]\,a^{-\delta_j(s)}
   \le\sum_s\Pr_{\mathrm{aux},\,t}[t\in T_s]
   =\Pr_{\mathrm{aux},\,t}\Bigl[t\in\bigcup_s T_s\Bigr]\le1 .
\]
Average over the exposed data. By convexity,
$a^{-\bE[\delta_j]}\le\bE[a^{-\delta_j}]\le1$, and $0<a<1$
implies $\bE[\delta_j]\le0$. Restoring the prices by \eqref{eq:restore}
gives $\bE[\Delta]-(b+1)\bE[\wel]\le0$. This also completes the proof
of the descending guarantee and hence of Theorem~\ref{thm:upper}.
\end{proof}

\section{Lower Bound}\label{sec:lower}

The section is devoted to the following lower bound.

\begin{theorem}\label{thm:lower}
For every sufficiently large $n$ there are a public downward-closed
feasibility system on $[n]$ containing all singletons and a finite-support
distribution on $(0,1]$ with the following property. If the values are iid
draws from this distribution, every randomized OSP mechanism satisfies
\[
                 \bE[\opt(v)]\ \ge\ \Omega(\gap(n))\,\bE[\wel] .
\]
The mechanism may know the distribution, make arbitrary signed transfers,
and use unlimited computation. The bound requires no individual rationality
assumption.
\end{theorem}

Recall that $\wel$ is the sum of the values of served agents,
$\opt(v)$ is the largest such sum over feasible sets, and
$\gap(n)=\log\log n/\log\log\log n$.
In the following subsections, we first reduce OSP mechanisms to query policies, which are more powerful, but also cleaner and easier to reason about.
We then construct and fix a public feasibility system that is hard enough.
On that same feasibility system we bound the welfare attainable by any query policy and exhibit a high-value feasible set when all values are known.
The two are separated by a factor of $\Omega(\gap(n))$.

\subsection{Relaxing OSP Mechanisms to Query Policies}\label{sec:queries}

Fix a common finite value space $\cV$ for each agent. A \emph{query policy} starts
with all agents \emph{uncertain}, meaning that it has yet to commit to
serving or excluding them. For each uncertain agent $i$ it maintains a running
set $V_i$ of possible values, initially their entire value space $\cV$. A query chooses an
uncertain agent $i$ and one value $t \in V_i$ in their running set and asks whether it is
their actual value, i.e., whether $t = v_i$. A yes answer is a \emph{hit} and a no answer is a \emph{miss}.
\begin{itemize}
\item On a miss, prune the queried value $t$ from the running set $V_i$, i.e., let $V_i \gets V_i \setminus \{t\}$. The agent remains uncertain,
even if there is now only one possible value, until the policy queries it
or stops.
\item On a hit, the policy learns the agent's value and immediately commits
to serving or excluding them. This decision is irrevocable and they receive
no further queries.
\end{itemize}
The policy may use the public feasibility system, the prior and a random
seed independent of the values. It learns about the realized values only
through query replies. It can interleave agents and choose queries using all
earlier replies. The set of winners chosen so far must remain feasible. On stopping, any agent still
uncertain goes unserved. The policy makes no payments and faces no incentive
constraints. We only ask it to reproduce the set of served agents of any given OSP mechanism.

\begin{lemma}[Query policy reduction]\label{lem:query}
On a finite product domain where every agent's value space is $\cV$, the prescribed allocation of a
deterministic OSP mechanism can be reproduced on every profile by a query
policy. It queries each agent-value pair at most once. Consequently, at most
$n|\cV|$ queries are needed.
\end{lemma}

\begin{proof}
Simulate the prescribed truthful play in the OSP tree. At each step keep the
product of the running sets of possible values, retaining a hit value as a singleton
for the simulation. This is precisely the set of profiles consistent with
the query answers, since each answer restricts one coordinate. Maintain
two invariants. Every profile in this product reaches the simulated history,
and every commitment agrees with the eventual allocation at every such
profile. Both hold at the root.

Suppose agent $i$ acts at the current node. If two values in their running set
$v_i^-<v_i^+$ prescribe different actions, call them a \emph{discriminating
pair}. We claim that $v_i^-$ implies certain exclusion or $v_i^+$ implies
certain inclusion on the current product. Otherwise there is a continuation
of prescribed play with service at $v_i^-$ and another with exclusion at
$v_i^+$. Note that the two continuations allow other agents to report differently between them following the prescribed strategies.
Let $v_{-i}^-$ and $v_{-i}^+$ be the values that generate the respective continuations.
Write $p_i^-,p_i^+$ for the payments of $i$ on these two continuations.

Both cross profiles obtained by switching only $i$'s value, $(v_i^-, v_{-i}^+)$ and $(v_i^+, v_{-i}^-)$, are also in the product of the running sets of possible values.
They reach this same information set. A deviation for the lower value
can agree with the prescription up to the current information set and
imitate the higher value from there on. With the other agents from the
second continuation (i.e., of values $v_{-i}^+$) this leads to the outcome prescribed for $(v_i^+, v_{-i}^+)$, which gives $i$ utility $-p_i^+$. The lower value's prescribed
utility in the first continuation (where the other agents have values $v_{-i}^-$) must be at least that large.
As a result,
\[
    v_i^- - p_i^- \ge -p_i^+.
\]
Together with the reverse imitation by the higher value, this gives
\[
                    v_i^- - p_i^- \ \ge\ -p_i^+\ \ge\ v_i^+ - p_i^- .
\]
Indeed, the information set is the same for these comparisons and the
actions differ there. Perfect recall lets the deviation continue the
imitation thereafter. The OSP comparison at the original information set
applies in particular to these continuations through the specified history,
even if the agent observes only part of it. The display contradicts
$v_i^-<v_i^+$.
In other words, from this information set onward, either $v_i^-$ is certainly excluded, or $v_i^+$ is certainly included.

Call a value with the certain allocation described above an \emph{anchor value}.
An anchor value exists whenever a discriminating pair exists --- in other words, whenever the running set of values for the current acting agent $i$ leads to at least two prescribed actions.
Query one such anchor value, breaking ties arbitrarily. On a hit commit to
the corresponding inclusion or exclusion and keep only the hit value.
On a miss prune the anchor value from the running set.
Either operation preserves the two invariants. In particular all committed
winners belong to every remaining final allocation, so they are jointly
feasible by downward closure.

Repeat at the same node while there is a discriminating pair. Once all
values in the running set prescribe the same action, follow its edge in the
OSP tree without another query. This includes agents already resolved by a hit.
At a terminal history the allocation is fixed. For each still uncertain
winner query the values in their running set in any order until a hit, and serve them.
Leave all other uncertain agents unserved. These final queries ensure that
every winner is committed on a hit. Every query prunes a value or resolves
an agent, and the simulated play terminates since it follows the prescribed
path of the actual profile. This proves the bound and pointwise agreement.
\end{proof}

For a randomized OSP mechanism we can first fix its value-independent
seed and perform this simulation. The bounds below will be uniform in the
resulting policy. Thus we can average over the seed at the end.
Accordingly, from now on, we focus on deterministic query policies.

\subsection{The Randomized Tree Construction}\label{sec:tree}

The following tree construction is structurally very similar to that of \citet{afshinmehr26}, which is natural from a technical perspective given the connection between clock auctions and OSP mechanisms.
We give a complete description nonetheless since there are differences concerning particularly the choice of parameters, and to be self-contained.
We assign a set of agents to each node of a tree. The root contains all $n$ agents. Each child inherits a subset of its
parent's agents. A set is feasible if it is contained in the set of agents
at some leaf. A policy that has promised service to
specific agents must find a leaf containing \emph{all} of them. The first-best benchmark, on the other hand, can choose which agents to keep as it goes down a path. We adjust the
branching factors and the frequencies of the different values to make this
distinction matter even for a policy that can query the highest values first.

\paragraph{Parameters and ranks.}
The notation in this section is local to the lower bound. In particular
$\ell$ now counts both possible values and the number of edges on a path
from the root to a leaf. The integer $m = \Theta(\gap(n))$ measures the desired welfare gap.
To specify their dependence on $n$, for a candidate integer $m\ge2$ set
\[
  \ell=(16m)^{2m},\qquad q_j=\ell^{3j}\quad(0\le j<\ell),\qquad
  Q=\sum_{j=0}^{\ell-1}q_j .
\]
Use the largest $m$ for which $\ell Q\le\sqrt n$. Such an integer exists
for sufficiently large $n$ and tends to infinity with $n$. We have
$\ell^{3(\ell-1)}\le Q\le 2\ell^{3(\ell-1)}$ by the geometric sum.
In particular, $\ell = O(\log n)$ and $m=\Theta(\gap(n))$.

We quickly state the value distribution here, although it will not enter the actual analysis until later subsections.
Independently for each $i$, draw a rank $r_i$ with
$\Pr[r_i=j]=q_j/Q$ and set $v_i=\ell^{-2r_i}$. Thus the common value
space is $\cV=\{1,\ell^{-2},\ell^{-4},\ldots,\ell^{-2(\ell-1)}\}$. A larger rank means a
smaller, more frequent value.
Some of the parameter choices above are to make the value distribution hard, which will become clear later.
The construction of the feasibility system below is conceptually largely independent (and probabilistically precisely independent) of the value distribution.

\paragraph{Feasibility system.}
Set
\begin{equation}\label{eq:scale}
      d=\left\lceil\frac{n}{\ell Q}\right\rceil,\qquad
      b_j=d\ell^{2j}\quad(0\le j<\ell).
\end{equation}
A group of $b_j$ agents of rank $j$ is worth $d$ at every level $j$.
Start with a root at level zero containing all agents. For a node $u$
write $N_u$ for the set of agents it contains. Each node at level $j<\ell$
has $\ell^{b_j}$ children. We call $\ell^{b_j}$ the branching factor and
$b_j$ the branching exponent at level $j$. Each child inherits each member of $N_u$
independently with probability $1/\ell$, using fresh coins for every
child and agent. Nodes at level $\ell$ are leaves. Declare
\[
       \cF=\{S\subseteq[n]: S\subseteq N_u\text{ for some leaf }u\}.
\]
This feasibility system is downward-closed. Different nodes are counted separately
even if they happen to contain the same agents. The tree coins and the
ranks are independent. In fact, we will fix the entire tree before drawing
any ranks. The joint choice of parameters only matches the sizes of the
rank classes to the branching factors.

Along a fixed path of $j$ edges from the root, each agent is inherited
with probability $\ell^{-j}$. The product of a rank's weight and its value
is $\ell^{3j}\ell^{-2j}=\ell^j$, exactly the reciprocal of this probability.
A given child inherits a specified set of $b_j$ agents from its parent
with probability $\ell^{-b_j}$, the reciprocal of the number of children.
In contrast the expected number of rank-$j$ agents in a level-$j$ node,
averaging over tree and ranks, is $n\ell^{2j}/Q$, of order $\ell b_j$.
A free choice from a pool of this size will allow the first best to retain
$m b_j$ agents at the step to the next level.

\paragraph{Two estimates used below.}
The choice of $m$ gives $d\ge\sqrt n$, and the ceiling in \eqref{eq:scale}
gives $\ell d/2\le n/Q\le\ell d$. Using $Q\ge\ell^{3j}$, we obtain
\begin{equation}\label{eq:size-scale}
       n/\ell^j \ \ge\ (n/Q)\ell^{2j}
                    \ \ge\ \ell b_j/2 \qquad (j<\ell).
\end{equation}
In particular $b_j\le n$. Since $b_j$ grows by a factor $\ell^2$ per
level, $\sum_{h<j} b_h\le b_j/(\ell^2-1)$. Thus the number of nodes
at level $j+1$ satisfies
\begin{equation}\label{eq:positions}
           \ell^{\,\sum_{h=0}^j b_h}\le\ell^{3b_j/2}.
\end{equation}
We may also use this upper bound for the number of parents at level $j$.

\subsection{Fixing a Deterministic Hard Instance}\label{sec:hard}

Now we show a deterministic tree exists that is hard enough, and fix such a tree for later analysis.
We will need three (groups of) properties of this public tree. The {\em size property} ensures a predictable supply
of agents at each level. The {\em inheritance property} lets the first best choose from that
supply while keeping agents already chosen. The {\em sparsity property} limits the number of
children in which a query policy's particular commitments or remaining opportunities
can be unusually valuable. The policy sees the tree, so the sparsity
property must hold simultaneously for \emph{every} choice of the set or
weight vector being tested.

\begin{definition}[Hard tree]\label{def:hard}
A tree as above is hard if the following properties hold for every
$0\le j<\ell$.
\begin{enumerate}[leftmargin=2em]
\item \textbf{Size.} Every level-$j$ node $u$ has
$n/(2\ell^j)\le |N_u|\le 2n/\ell^j$.
\item \textbf{Inheritance.} At each level-$j$ node $u$, take any disjoint
$A,B\subseteq N_u$ with $|A|\le b_j/4$ and $|B|=\ell b_j/8$.
Some child $v$ has $A\subseteq N_v$ and $|B\cap N_v|\ge m b_j$.
\item \textbf{Sparsity.} Both counts below are over the \emph{whole}
level $j+1$. For a level-$(j + 1)$ node $v$ let $u$ denote its (level-$j$) parent.
\begin{enumerate}[label=\textup{(\roman*)},leftmargin=2em]
\item For each $A\subseteq[n]$ with $|A|>2b_j$, fewer than $n$ level-$(j + 1)$ nodes
$v$ have $A\subseteq N_v$.
\item For each vector $w\in[0,2\ell^{-2(j+1)}]^n$, fewer than $n$ level-$(j + 1)$ nodes
$v$ satisfy both
\begin{equation}\label{eq:sparse}
             w(N_u)/\ell\le10\ell d,\qquad
             w(N_v)> w(N_u)/\ell+d ,
\end{equation}
where $w(S)$ is the sum of the entries in $S$.
\end{enumerate}
\end{enumerate}
\end{definition}

The existence of a hard tree is essentially because of concentration.
Below we state and prove a concentration inequality that is used repeatedly.

\paragraph{A tail bound for changing one entry at a time.}
We use the same tail bound twice, both for fixing a hard tree and for bounding a query policy's performance over random values. When generating the tree, reveal
one inheritance coin at a time. When analyzing a policy on the fixed tree,
reveal one query answer at a time. In both cases the quantity of interest is a sum of
bounded entries.
Imagine an adaptive process where these entries are updated one at a time, and the entry being updated cannot increase in conditional expectation. We need a bound on a rise at \emph{any} later time, including
when we start watching partway through the process.

\emph{Local notation for the estimate.}
Use $X_{t,i}$ for entry $i$ after step $t$, $X_t$ for their sum, and
$\cH_t$ for the information available at that step. A parameter $z$
specifies the upward deviation we want to rule out. The two scales $C_1$
and $C_2$ bound an individual entry and the initial total respectively.
We distinguish them because individual weights will be much smaller in
the first application.

\begin{lemma}\label{lem:tail}
Fix a finite horizon $T$ and let
$\cH_0\subseteq\cdots\subseteq\cH_T$ be the $\sigma$-fields
of the successive histories. For a fixed finite list
of entries let $X_{t,i}\in[0,C_1]$ be determined by $\cH_t$ and let
$X_t=\sum_i X_{t,i}$, where $C_1 > 0$ is a constant. Suppose $X_0\le C_2$ for a constant $C_2>0$.
At each $t<T$, the history $\cH_t$ selects at most one index $i$
for replacement. All other entries stay fixed, and for the selected index
\[
                   \bE[X_{t+1,i}\mid\cH_t]\le X_{t,i}.
\]
For any $0<z\le C_2$,
\[
    \Pr\bigl[\exists\,t\le T:\ X_t>X_0+z\mid\cH_0\bigr]
                     \le \exp\!\left(-\frac{z^2}{4C_1C_2}\right).
\]
\end{lemma}

\begin{proof}
Condition on the initial history, so $X_0$ is known. Freeze the entries
after the first crossing of $X_0+z$. This leaves the crossing event
unchanged, and the hypotheses still hold because whether we have stopped
is known at each step. For the rest of the proof use the frozen process.

\emph{To measure large increases, choose the exponential parameter
$\lambda=z/(2C_2)$ and write $P_t$ for the following product.}
We divide each entry by $C_1$ so that it lies in $[0,1]$ after normalization.
\[
           P_t=\prod_i\left(1+(e^\lambda-1)\frac{X_{t,i}}{C_1}\right).
\]
With all but the selected entry fixed, this is an increasing affine
function of that entry. Hence $\bE[P_{t+1}\mid\cH_t]\le P_t$,
including an idle step. Iterated conditioning gives
$\bE[P_T\mid\cH_0]\le P_0$. This is why a product of linear
factors is useful even though we seek an exponential bound on a sum.

For $0\le x\le 1$, the chord bound for the convex exponential gives
$e^{\lambda x}\le 1+(e^\lambda-1)x$, and $1+y\le e^y$ gives the reverse
estimate with exponent $(e^\lambda-1)x$. Since $z\le C_2$, we have $0<\lambda\le1/2$, so
the terms of degree at least two in $e^\lambda$ sum to at most
$\lambda^2\sum_{k\ge2}1/k!<\lambda^2$. Applying the bounds with $x=X_{t,i}/C_1$ and multiplying over $i$ yields
\[
 e^{\lambda X_t/C_1}\le P_t\le e^{(\lambda+\lambda^2)X_t/C_1}.
\]
On a crossing the frozen final product exceeds
$e^{\lambda(X_0+z)/C_1}$. By Markov's inequality conditional on
$\cH_0$, the bound on $\bE[P_T\mid\cH_0]$ and $X_0\le C_2$,
the crossing probability is at most
\[
       P_0 e^{-\lambda(X_0+z)/C_1}
       \le \exp\!\left(\frac{(\lambda+\lambda^2)X_0-\lambda(X_0+z)}{C_1}\right)
       \le \exp\!\left(\frac{\lambda^2 C_2-\lambda z}{C_1}\right)
       =\exp\!\left(-\frac{z^2}{4C_1C_2}\right). \qedhere
\]
\end{proof}

We will also use an elementary two-sided bound.
For this calculation let $X$ be the sum of iid Bernoulli variables with total
mean $\mu$. Then
\begin{equation}\label{eq:binomial}
         \Pr[X\notin[\mu/2,2\mu]]\le 2e^{-\mu/16}.
\end{equation}
Indeed a trial with success probability $p$ contributes a factor
$1+p(e^t-1)\le e^{p(e^t-1)}$ to $\bE[e^{tX}]$.
Multiplication gives $\bE[e^{t(X-\mu)}]\le e^{\mu(e^t-1-t)}
\le e^{\mu t^2}$ for $t=\pm1/4$, by the same series estimate.
Either tail is a deviation of at least $\mu/2$. Apply Markov's inequality
with the corresponding sign to get $e^{\mu/16-\mu/8}$ for each tail.

Now we are ready to show that a hard tree results from the randomized construction with high probability.

\begin{lemma}\label{lem:hard}
The random tree is hard with probability $1-o(1)$ as $n$ tends to infinity.
In particular a deterministic hard tree exists.
\end{lemma}
\begin{proof}
The proof and the properties to be established concern only the random construction of the tree, and not the values.
Recall $b_j=d\ell^{2j}$, $d\ge\sqrt n$, $\ell\to\infty$ and $\ell=O(\log n)$.

\paragraph{Size property.}
At a fixed node at level $j$, each agent has been inherited independently
with probability $\ell^{-j}$. The mean size is $n/\ell^j\ge\ell b_j/2$
by \eqref{eq:size-scale}. By \eqref{eq:binomial} and \eqref{eq:positions}
the probability of a failure at any internal node is at most
\[
              \sum_{j<\ell} 2\ell^{3b_j/2}e^{-\ell b_j/32}=o(1).
\]
Indeed $\ell/32-(3/2)\ln\ell\ge\ell/64$ for large $\ell$, and $b_j\ge d$.
The size property imposes no bound on leaves.

\paragraph{Inheritance property.}
Condition on the tree through level $j$. Fix a parent and disjoint sets
$A,B$ as in Definition~\ref{def:hard}. Split $B$ into $m b_j$ groups of
size $\ell/(8m)$, an integer since $\ell=(16m)^{2m}$. A child inherits
at least one agent from a given group with probability
\[
  1-(1-1/\ell)^{\ell/(8m)}
  \ge1-e^{-1/(8m)}\ge 1/(16m),
\]
using $e^x\ge1+x$ and $x/(1+x)\ge x/2$ for $0\le x\le1$.
The groups and $A$ are disjoint. Thus a child keeps all of $A$ and hits
all groups with probability at least
\[
         \ell^{-b_j/4}(16m)^{-m b_j}=\ell^{-3b_j/4}.
\]
This is the reason for choosing $\ell$ as a function of $m$. With
$\ell^{b_j}$ independent children, failure for this pair has probability
at most $\exp(-\ell^{b_j/4})$. There are at most $3^n$ disjoint pairs.
A union bound over pairs, parents and levels costs at most
$\ell\,3^n\ell^{3n/2}\exp(-\ell^{d/4})=o(1)$, since $b_j\le n$ and
$\ell^{d/4}$ grows faster than $n\ln\ell$.

\paragraph{Sparsity property.}
Again condition through level $j$, leaving all children at the next level
conditionally independent. For a fixed $A$ of size greater than $2b_j$,
a particular child retains $A$ with probability at most $\ell^{-2b_j}$,
including probability zero if the parent lacks a member.

For part (ii) of the sparsity property, first round each coordinate down to a multiple
of $1/n$. This preserves the parent cap in \eqref{eq:sparse} and decreases
the child's weight by at most one. Since $d\ge2$, every offending child
still exceeds its rounded parent mean by more than $d/2$. Thus it is enough
to test the at most $(n+1)^n$ rounded vectors at this smaller deviation,
as each coordinate is at most one.

Fix one rounded vector $w$ and a child whose parent satisfies the cap.
Start with entries $w_i/\ell$ for $i\in N_u$ and replace each, one at a time,
by $w_i$ upon inheritance and zero otherwise. Each replacement preserves
its conditional mean. The initial sum is $w(N_u)/\ell$, the final sum
is $w(N_v)$, and Lemma~\ref{lem:tail} with $C_1=2\ell^{-2(j+1)}$,
$C_2=10\ell d$ and $z=d/2$ bounds the probability of the required
increase by
\[
 \exp\!\left(-\frac{(d/2)^2}{4(2\ell^{-2(j+1)})(10\ell d)}\right)
       =e^{-\ell b_j/320}\le\ell^{-2b_j}
\]
for sufficiently large $\ell$. Children of parents violating the cap
do not enter the count.

For either fixed test, if at least $n$ children offend then some $n$
distinct nodes all offend. Using conditional independence and
\eqref{eq:positions}, the probability is at most
$(\ell^{3b_j/2}\ell^{-2b_j})^n=\ell^{-nb_j/2}$.
This bound is uniform in the conditioning. Average and sum over the tests
and levels to obtain
\[
        \ell\bigl(2^n+(n+1)^n\bigr)\ell^{-nd/2}=o(1).
\]
This proves both parts of the sparsity property and establishes the lemma.
\end{proof}

Fix any such tree from now on. Its feasibility system contains every
singleton. Indeed, a parent containing a given agent has at least
$\ell b_j/4$ agents by the size property and \eqref{eq:size-scale}. Use the singleton
as $A$, choose $\ell b_j/8$ others as $B$, and invoke the inheritance property.
Repeating preserves the agent to a leaf. The tree is now public, and only the
independent ranks remain to be drawn.

\subsection{Scores for Agents and Nodes}\label{sec:scores}

Now we introduce auxiliary scores that change over time for agents and nodes.
They help control the progress of a query policy.
Fix a query policy. Recall that $r_i$ is the rank of agent
$i$, with weight $q_j=\ell^{3j}$ at rank $j$ and value $\ell^{-2j}$ there.
A query at a value therefore maps to a single rank. After $t$ queries let
$W_t$ be the set of winners chosen so far. For each uncertain agent $i$ let
$R_{t,i}$ be their running set of possible ranks and
$Q_{t,i}=\sum_{j\in R_{t,i}}q_j$ the total weight of these ranks.
Given the history, agent $i$'s conditional probability of rank $j\in R_{t,i}$
is $q_j/Q_{t,i}$. Indeed the answers determine the queries of the fixed
policy, and each answer restricts a single coordinate of the product
distribution. A query to agent $i$ leaves the conditional rank
distributions of the other agents unchanged.

\paragraph{What to credit at level $j$.}
At any time $t$, an agent $i$'s score depends on what the policy has learned and decided about $i$, and the level at which the score is evaluated.
The score of a node $u$ is then simply the sum of the scores of the agents in $N_u$.
We want the score of a leaf containing all winners to cover their entire
welfare. At level $j$, we count a winner's value in the score only if their rank is below $j$.
The rationale is that there are too many agents of rank at least $j$ at a level-$j$ node, and very few of them can be eventually inherited together by a downstream leaf.
Thus moving to a child adds just one rank into the score, and by the leaves every rank
counts. Uncertain agents need some credit too --- they are {\em potentially} valuable, since a single query may turn
one into a winner. However, crediting their full expected values at the root would
already give $(n/Q)\sum_{j'<\ell}\ell^{j'}$, much too large for a bound of
order $\ell d$.  We need something more conservative.

For an uncertain agent $i$, we write the score as a fraction with the
same denominator $Q_{t,i}$ as the conditional rank probabilities.
Each remaining rank $j'<j$ contributes $q_{j'}\ell^{-2j'}=\ell^{j'}$
to the numerator to cover the possibility of a hit and service. For the remaining
$k=|\{j'\in R_{t,i}:j'\ge j\}|$ ranks at least $j$, allocate $\ell^j$ to the first
and $\ell^{j-1}$ to each additional one when $k>0$.
This part of the score is carefully chosen so that the subsequent argument can go through.

Formally, for each time $t$, agent $i$, and level $j$, define
\begin{equation}\label{eq:score}
 s_{t,i,j}=
 \begin{cases}
 \displaystyle Q_{t,i}^{-1}\left(
      \bI[k>0]\bigl(\ell^j+(k-1)\ell^{j-1}\bigr)
      +\sum_{R_{t,i} \ni j'<j}\ell^{j'}\right)
      &\text{if $i$ is uncertain},\\[6pt]
 v_i\bI[r_i<j] &\text{if $i$ is served},\\
 0 &\text{if $i$ is excluded}.
 \end{cases}
\end{equation}
In the above, $k=|\{j'\in R_{t,i}:j'\ge j\}|$.
For each node $u$ at level $j$ let $S_{t,u}=\sum_{i\in N_u}s_{t,i,j}$.
Each entry $s_{t, i, j}$ belongs to $[0,1]$. Indeed, for an uncertain agent in particular, the numerator term assigned to
each remaining rank $j'$ is at most $\ell^{j'}\le q_{j'}$. There are at most
$\ell$ terms, each at most $\ell^j$, and all but at most one are bounded
by $\ell^{j-1}$. Thus the numerator is at most
$\ell^j+(\ell-1)\ell^{j-1}\le 2\ell^j$. These statements include $j=0$,
where the extra terms are $1/\ell$, and $j=\ell$, where $k=0$.

At time $t$, let $\cH_t$ denote the history so far, including everything that has happened until the $t$-th query finishes.
The following lemma shows that the score of each agent cannot increase in expectation after each query.
\begin{lemma}[Monotonicity over time]\label{lem:monotone}
At each time $t$ and level $j$, conditional on any history $\cH_t$, the expected next score of the agent $i$ queried next is at most their current score, i.e.,
\[
    \bE[s_{t + 1, i, j} \mid \cH_t] \le s_{t, i, j}.
\]
All other agents' scores
stay fixed. Consequently the same conditional inequality holds for every
fixed node.
\end{lemma}
\begin{proof}
Fix a level $j$ and condition on the history $\cH_t$. Since the policy
is deterministic, this history determines the agent $i$ queried next
and the rank $j'\in R_{t,i}$ being tested.
\emph{To track the effect of pruning a rank, write $F_j(R)$ for the numerator in
\eqref{eq:score} for an uncertain agent with remaining set $R$, with
$F_j(\varnothing)=0$.}

A hit has conditional probability $q_{j'}/Q_{t,i}$. The next score is
$\ell^{-2j'}\bI[j'<j]$ if the policy serves $i$ and zero otherwise.
A miss has conditional probability $(Q_{t,i}-q_{j'})/Q_{t,i}$. Its numerator
cancels the denominator of the new score, so the miss contributes
$F_j(R_{t,i}\setminus\{j'\})/Q_{t,i}$ to the conditional expectation.
This expression is zero when a miss is impossible, since then $R_{t,i}=\{j'\}$.
Combining the two cases and using $q_{j'}\ell^{-2j'}=\ell^{j'}$ gives
\[
 \bE[s_{t+1,i,j}\mid\cH_t]
 \le \frac{\ell^{j'}\bI[j'<j]+F_j(R_{t,i}\setminus\{j'\})}{Q_{t,i}}
 \le \frac{F_j(R_{t,i})}{Q_{t,i}}=s_{t,i,j}.
\]
For the second inequality, if $j'<j$, pruning $j'$ removes exactly
$\ell^{j'}$ from the numerator. If $j'\ge j$, a hit contributes zero
and pruning $j'$ reduces the contribution of the $k$ ranks at least $j$
by $\ell^j$ when $k=1$ and by $\ell^{j-1}$ when $k>1$.

The query changes no other agent's status or set of possible ranks, so
their scores stay fixed. Summing over the agents in $N_u$ gives
$\bE[S_{t+1,u}\mid\cH_t]\le S_{t,u}$ for every node $u$ at level $j$.
\end{proof}

\paragraph{Initial scores.}
Initially $Q_{0,i}=Q$ for each agent $i$. At the root the score is at most
$2n/Q\le 2\ell d$. At an internal node $u$ of level $j$, the size property of the hard tree and the
numerator bound give
\begin{equation}\label{eq:initial}
            S_{0,u}\le \frac{2n}{\ell^j}\frac{2\ell^j}{Q}
                       \le 4\ell d .
\end{equation}
This holds for leaves as well. At level $\ell-1$ the only possible rank
at least $\ell-1$ is $\ell-1$ itself. Its numerator contribution is already
$\ell^{\ell-1}$, exactly as at level $\ell$. Passing to a leaf can therefore
only remove initial contributions.

\subsection{Exceptional Nodes and Welfare of Query Policies}\label{sec:policy}

Note that at any time $t$, there exists a leaf $u$ which contains all winners $W_t$ so far.
Its score $S_{t, u}$ upper bounds the current welfare $v(W_t)$.
So, if we manage to bound $S_{t, u}$ uniformly across all nodes (or even just all leaves), that bound immediately translates to a welfare bound.
This is intuitively possible, since the score of any particular node is unlikely to rise much over any particular period of time. However, there
are too many nodes to apply this statement to all of them and take a union bound.
Instead, we track a child only if it contains every winner so far and its score has pulled far ahead of its parent's.
We call such nodes {\em exceptional}, and show below that the total number of exceptional nodes can be controlled.

\begin{definition}
At time $t$ a child $v$ of $u$ is \emph{exceptional} if
\[
 W_t\subseteq N_v,\qquad S_{t,v}\le10\ell d,\qquad
 S_{t,v}>S_{t,u}+3d .
\]
\end{definition}
The cap on the child's score allows us to apply Lemma~\ref{lem:tail} from
this time forward. We will verify that the first time we need to track a
child, its score still meets the cap.

\begin{lemma}\label{lem:few}
At any fixed time $t$ and history $\cH_t$, fewer than $n$ children at each level $j$ are exceptional.
In particular, there are fewer than $n\ell$ exceptional nodes in total.
\end{lemma}
\begin{proof}
Fix a parent level $j<\ell$. If $|W_t|>2b_j$, part (i) of the sparsity
property in Definition~\ref{def:hard} implies that fewer than $n$ children
contain $W_t$.
Suppose henceforth that $|W_t|\le2b_j$. Along an edge to such a child,
all winners are present at both endpoints. The increase in their score
is exactly the value of the rank-$j$ winners and is at most
$2b_j\ell^{-2j}=2d$. Thus an exceptional child must gain more than $d$
from uncertain agents alone.

To apply part (ii) of the sparsity property at this history and level,
use a \emph{single} vector $w$ for all parents. Set $w_i=s_{t,i,j+1}$ if $i$ is uncertain and
some rank in $R_{t,i}$ is strictly greater than $j$. Set $w_i=0$ otherwise.
For an uncertain agent with no remaining rank above $j$, the entry is the
same at both levels if they are inherited. Indeed the only possible term
moving into the sum over lower ranks is $\ell^j$, already credited in full.
If the child does not inherit them, the total can only decrease.

For a nonzero entry, $Q_{t,i}\ge\ell^{3(j+1)}$ and the numerator at
level $j+1$ is at most $2\ell^{j+1}$. Hence $w_i\le2\ell^{-2(j+1)}$.
Also $w_i/\ell\le s_{t,i,j}$. To see this, recall that $k$ counts the
remaining ranks at least $j$. If $j$ is absent, these ranks contribute
$\ell^{j+1}+(k-1)\ell^j$ to the child numerator. If $j$ is present, then
$k\ge2$ and they contribute
$\ell^j+\ell^{j+1}+(k-2)\ell^j$, the same amount. In both cases this
is $\ell$ times their previous contribution. Terms below $j$ and the
denominator stay fixed.

It follows that the increase from uncertain agents is at most
$w(N_v)-w(N_u)/\ell$. For an exceptional child the parent satisfies
$w(N_u)/\ell\le S_{t,u}<S_{t,v}\le10\ell d$, and the increase exceeds
$d$. These are precisely the two inequalities in \eqref{eq:sparse}.
By part (ii) of the sparsity property, fewer than $n$ such children exist
across the level.
\end{proof}

Now we are ready to bound the welfare of a query policy.

\begin{lemma}\label{lem:policy}
On the fixed tree every query policy satisfies
$\Pr[\wel>9\ell d]=o(n^{-2})$ and hence $\bE[\wel]\le9\ell d+o(1)$.
The bounds are uniform over policies.
\end{lemma}
\begin{proof}
Fix a query policy. Each agent can be queried at most once at each of
the $\ell$ ranks, so there are at most $T=n\ell$ queries. Pad a shorter
run with idle steps, leaving all scores fixed, including those of uncertain
agents who go unserved. Recall that $\cH_t$ records the history through
step $t$, including the query answers and the resulting decisions.

\paragraph{Tracking over time.}
We can afford to track only a few nodes, and we must choose them using
the information available when tracking begins.
\emph{To record these choices, let $U_t$ consist of all nodes exceptional
at time $t$, together with the root if $t=0$.}
The history $\cH_t$ determines $W_t$ and all current scores, hence also
$U_t$. By Lemma~\ref{lem:few}, the definition of an exceptional node
and the initial bound $2\ell d$ at the root,
\[
    |U_t|\le n\ell+\bI[t=0],\qquad
    S_{t,u}\le 10\ell d\quad (u\in U_t).
\]

Fix $0\le t\le T$ and condition on $\cH_t$. For each $u\in U_t$ at
level $j$, we track $S_{t',u}=\sum_{i\in N_u}s_{t',i,j}$ from $t'=t$
through $T$. At each $t\le t'<T$, the history $\cH_{t'}$ determines
which entry, if any, the next step can change. By \eqref{eq:score} and
Lemma~\ref{lem:monotone},
\[
    0\le s_{t',i,j}\le 1,\qquad
    \bE[s_{t'+1,i,j}\mid\cH_{t'}]\le s_{t',i,j}
    \quad (i\in N_u).
\]
Apply Lemma~\ref{lem:tail} with initial history $\cH_t$, horizon $T-t$,
$C_1=1$, $C_2=10\ell d$ and $z=d$. This gives
\[
 \Pr\Bigl[\max_{t\le t'\le T} S_{t',u}>S_{t,u}+d \,\Bigm|\, \cH_t\Bigr]
 \le \exp\!\left(-\frac{d^2}{4\cdot 1\cdot 10\ell d}\right)
 =e^{-d/(40\ell)}.
\]
The bound covers all later times, even if $u$ ceases to be exceptional.

\emph{To combine the bounds over starting times, let $E_t$ be the event
that $S_{t',u}>S_{t,u}+d$ for some $u\in U_t$ and $t\le t'\le T$.}
Since $U_t$ is fixed given $\cH_t$, the conditional union bound gives
\[
 \Pr[E_t\mid\cH_t]
 \le \sum_{u\in U_t}
 \Pr\Bigl[\max_{t\le t'\le T} S_{t',u}>S_{t,u}+d \,\Bigm|\, \cH_t\Bigr]
 \le |U_t|e^{-d/(40\ell)}.
\]
We average over $\cH_t$ for each $t$ and take a union bound over starting times.
\begin{align*}
 \Pr\Bigl[\bigcup_{t=0}^T E_t\Bigr]
 &\le \sum_{t=0}^T \Pr[E_t]
 =\sum_{t=0}^T \bE\bigl[\Pr[E_t\mid\cH_t]\bigr]\\
 &\le \sum_{t=0}^T (n\ell+\bI[t=0])e^{-d/(40\ell)}
 =\bigl(1+(n\ell+1)n\ell\bigr)e^{-d/(40\ell)}
 =o(n^{-2}),
\end{align*}
where the last step uses $d\ge\sqrt n$ and $\ell=O(\log n)$.

\paragraph{Passing the bound from parent to child.}
Fix an execution on which none of the events $E_t$ occurs. We can now
use the final winners $W_T$ to identify the nodes whose scores we need
to bound. Call a node $u$ \emph{compatible} if $W_T\subseteq N_u$.
Every ancestor of a compatible node is compatible, and $W_t\subseteq W_T$
at every time $t$. We prove by induction on the level $j$ that every
compatible node $u$ satisfies
\[
                  S_{t,u}\le(4\ell+5j)d\qquad(0\le t\le T).
\]
The root $u$ belongs to $U_0$, so $S_{t,u}\le S_{0,u}+d\le 2\ell d+d\le4\ell d$.

Suppose the claim holds at level $j$ and take a compatible child $v$
of a level-$j$ parent $u$. Use the parent's uniform bound plus $3d$
as a fixed threshold for the child. If $S_{t,v}$ never exceeds
$(4\ell+5j+3)d$, the conclusion follows. Otherwise let $t$ be the first
time it exceeds this threshold. By \eqref{eq:initial} we have $t>0$.
Only one entry can change and it lies in $[0,1]$, so
\[
 S_{t,u}+3d\ \le\ (4\ell+5j+3)d
       \ <\ S_{t,v}\ \le\ (4\ell+5j+3)d+1\ \le\ 10\ell d .
\]
Since $W_t\subseteq W_T\subseteq N_v$, the child $v$ is exceptional at
time $t$ and hence belongs to $U_t$. As $E_t$ does not occur, for every
$t\le t'\le T$ we have
\[
 S_{t',v}\le S_{t,v}+d\le(4\ell+5j+3)d+1+d\le(4\ell+5(j+1))d.
\]
Before $t$ the score was at most the threshold, completing the induction.

Feasibility supplies a leaf $u$ with $W_T\subseteq N_u$. At level $\ell$
every winner's rank is below $\ell$ and all other scores are nonnegative, so
\[
 \wel=\sum_{i\in W_T}v_i=\sum_{i\in W_T}s_{T,i,\ell}
 \le S_{T,u}\le (4\ell+5\ell)d=9\ell d.
\]
Thus $\Pr[\wel>9\ell d]\le\Pr[\bigcup_{t=0}^T E_t]=o(n^{-2})$.
Since $v_i\le1$ for every $i$, we always have $\wel\le n$, giving
\[
 \bE[\wel]\le 9\ell d+n\Pr[\wel>9\ell d]\le9\ell d+o(1).
\]
Both bounds are uniform over policies since the failure probability
bound depends only on $n$, $\ell$ and $d$.
\end{proof}

\subsection{Bounding First-Best Welfare}\label{sec:firstbest}

The only remaining step is to show that the first-best welfare is large enough.
Recall that a rank-$j$ agent has value $\ell^{-2j}$, so that $b_j=d\ell^{2j}$
such agents together are worth $d$. We will construct a feasible set in a top-down manner.
The feasible set collects $m b_j$ agents of each rank $j$ at level $j+1$, and preserves them all the way to the leaf by choosing the right child at each level.
The inheritance property of the hard tree makes this possible: because the group sizes grow geometrically, all previous choices together fit inside the
small set that the inheritance property preserves in full.

\begin{lemma}\label{lem:first}
On the same fixed tree, $\Pr[\opt(v)\ge m\ell d]\ge1-o(n^{-2})$.
In particular $\bE[\opt(v)]\ge(1-o(1))m\ell d$.
\end{lemma}
\begin{proof}
At a level-$j$ node $u$ with $j<\ell$
the number of rank-$j$ agents is binomial of mean
\[
      |N_u|\frac{\ell^{3j}}{Q}
          \ge\frac{n}{2\ell^j}\frac{\ell^{3j}}Q
          \ge\frac{\ell b_j}{4},
\]
using the size property of the hard tree and $n/Q\ge\ell d/2$. The concentration bound
\eqref{eq:binomial} and the node count \eqref{eq:positions} show
that the probability some such node contains fewer than $\ell b_j/8$
agents of its own rank is at most
\[
       \sum_{j<\ell}2\ell^{3b_j/2}e^{-\ell b_j/64}=o(n^{-2}).
\]
Indeed for large $\ell$ each term is at most $2e^{-\ell d/128}$ and
$d\ge\sqrt n$. This simultaneous event allows us to choose the path
\emph{after} seeing the ranks.
From now on, we condition on the event that each level-$j$ node contains at least $\ell b_j / 8$ rank-$j$ agents.

On the good event, start at the root with an empty set $A$ of previously
chosen agents. We will inductively ensure that upon reaching level $j$, we have $A\subseteq N_u$, and
\[
          |A|=m\sum_{h<j} b_h
                    \le\frac{m b_j}{\ell^2-1}\le b_j/4.
\]
Take any $\ell b_j/8$ rank-$j$ agents in $N_u$ as $B$ (they exist because of the event being conditioned on). They are disjoint
from $A$, whose ranks are strictly smaller. By the inheritance property, some child
contains all of $A$ and at least $m b_j$ members of $B$. Move to that
child and add exactly $m b_j$ of those members to $A$. This adds
$m b_j\ell^{-2j}=md$ to the value. After all $\ell$ steps the chosen
agents belong to a common leaf and form a feasible set of value $m\ell d$.
Nonnegativity gives the expectation bound.
\end{proof}

And now we are ready to put everything together and prove the lower bound.

\begin{proof}[Proof of Theorem~\ref{thm:lower}]
Use the public tree of Lemma~\ref{lem:hard} and the independent rank draws
of Section~\ref{sec:tree}. Fix the value-independent seed of a randomized
query policy. Lemma~\ref{lem:policy} gives $\bE[\wel]\le9\ell d+o(1)$
uniformly over the resulting deterministic policies. Averaging over the
seed gives the same bound for the randomized policy. By the reduction in
Section~\ref{sec:queries}, the bound also holds for every randomized OSP mechanism.
Lemma~\ref{lem:first} gives $\bE[\opt(v)]\ge(1-o(1))m\ell d$
for the same feasibility system and value distribution. For all sufficiently large
$n$ these inequalities imply
$\bE[\opt(v)]\ge (m/10)\bE[\wel]$. Since $m=\Theta(\gap(n))$, this is
the claimed bound.
\end{proof}

\section*{AI Disclosure}
\addcontentsline{toc}{section}{AI Disclosure}

The main results were discovered by GPT-6 and GPT-6.2 with minimal human intervention.
In particular, the lower bound was found almost instantly by GPT-6 given the lower bound for clock auctions by \citet{afshinmehr26} as input.
The author then conjectured that the lower bound was tight, and started a long-running multiagent Codex session aiming to find a matching upper bound, led initially by GPT-6 Astra on Max, and later by GPT-6.2 Astra on Max.
The session produced the target result after roughly one week of cumulative work.
The author then worked on digesting, restructuring, and simplifying both bounds, with the help of GPT-6.2 and GPT-6.3.
The main objectives were to make the mechanism, construction, and arguments more modular and less magical.
The work eventually converged into the current versions presented here, which are drastically different from the versions found originally by GPT.
The author used GPT-6.2 and GPT-6.3 to assist in writing, mostly in the main technical sections.
All sections were verified and polished by the author, who takes full responsibility for all content.

\phantomsection
\addcontentsline{toc}{section}{References}
\bibliographystyle{plainnat}
\providecommand{\doi}[1]{URL \url{https://doi.org/#1}}
\bibliography{ref}

@misc{afshinmehr26,
  author = {Mahyar Afshinmehr and Josh Ascher and Arash Ashuri and Vasilis Gkatzelis and Pouria Mahmoudkhan and Aviad Rubinstein and Daniel Schoepflin},
  title = {Tight approximation bounds for clock auctions},
  year = {2026},
  howpublished = {arXiv:2612.15114},
  url = {https://arxiv.org/abs/2612.15114}
}

@article{ashlagi18,
  author = {Itai Ashlagi and Yannai A. Gonczarowski},
  title = {Stable matching mechanisms are not obviously strategy-proof},
  year = {2018},
  journal = {Journal of Economic Theory},
  volume = {177},
  pages = {405--425},
  doi = {10.1016/j.jet.2018.07.001}
}

@inproceedings{bik07,
  author = {Moshe Babaioff and Nicole Immorlica and Robert Kleinberg},
  title = {Matroids, secretary problems, and online mechanisms},
  year = {2007},
  booktitle = {Proceedings of {SODA}},
  pages = {434--443},
  url = {https://www.cs.cornell.edu/~rdk/papers/matsec.pdf}
}

@inproceedings{bade17,
  author = {Sophie Bade and Yannai A. Gonczarowski},
  title = {{Gibbard--Satterthwaite} success stories and obvious strategyproofness},
  year = {2017},
  booktitle = {Proceedings of {EC}},
  pages = {565},
  doi = {10.1145/3033274.3085104}
}

@article{bikhchandani11,
  author = {Sushil Bikhchandani and Sven de Vries and James Schummer and Rakesh V. Vohra},
  title = {An ascending {Vickrey} auction for selling bases of a matroid},
  year = {2011},
  journal = {Operations Research},
  volume = {59},
  number = {2},
  pages = {400--413},
  doi = {10.1287/opre.1100.0888}
}

@inproceedings{chawla10,
  author = {Shuchi Chawla and Jason D. Hartline and David L. Malec and Balasubramanian Sivan},
  title = {Multi-parameter mechanism design and sequential posted pricing},
  year = {2010},
  booktitle = {Proceedings of {STOC}},
  pages = {311--320},
  doi = {10.1145/1806689.1806733}
}

@inproceedings{cgs22,
  author = {Giorgos Christodoulou and Vasilis Gkatzelis and Daniel Schoepflin},
  title = {Optimal deterministic clock auctions and beyond},
  year = {2022},
  booktitle = {Proceedings of {ITCS}},
  pages = {49:1--49:23},
  doi = {10.4230/LIPIcs.ITCS.2022.49}
}

@article{dfkl20,
  author = {Paul D{\"u}tting and Michal Feldman and Thomas Kesselheim and Brendan Lucier},
  title = {Prophet inequalities made easy: Stochastic optimization by pricing nonstochastic inputs},
  year = {2020},
  journal = {SIAM Journal on Computing},
  volume = {49},
  number = {3},
  pages = {540--582},
  doi = {10.1137/20M1323850}
}

@article{dgr17,
  author = {Paul D{\"u}tting and Vasilis Gkatzelis and Tim Roughgarden},
  title = {The performance of deferred-acceptance auctions},
  year = {2017},
  journal = {Mathematics of Operations Research},
  volume = {42},
  number = {4},
  pages = {897--914},
  doi = {10.1287/moor.2016.0835}
}

@article{esfandiari17,
  author = {Hossein Esfandiari and MohammadTaghi Hajiaghayi and Vahid Liaghat and Morteza Monemizadeh},
  title = {Prophet secretary},
  year = {2017},
  journal = {SIAM Journal on Discrete Mathematics},
  volume = {31},
  number = {3},
  pages = {1685--1701},
  doi = {10.1137/15M1029394}
}

@inproceedings{fggs22,
  author = {Michal Feldman and Vasilis Gkatzelis and Nick Gravin and Daniel Schoepflin},
  title = {{Bayesian} and randomized clock auctions},
  year = {2022},
  booktitle = {Proceedings of {EC}},
  pages = {820--845},
  doi = {10.1145/3490486.3538247}
}

@inproceedings{fsz15,
  author = {Moran Feldman and Ola Svensson and Rico Zenklusen},
  title = {A simple {$O(\log\log(\mathrm{rank}))$}-competitive algorithm for the matroid secretary problem},
  year = {2015},
  booktitle = {Proceedings of {SODA}},
  pages = {1189--1201},
  doi = {10.1137/1.9781611973730.79}
}

@article{fmpv23,
  author = {Diodato Ferraioli and Adrian Meier and Paolo Penna and Carmine Ventre},
  title = {New constructions of obviously strategyproof mechanisms},
  year = {2023},
  journal = {Mathematics of Operations Research},
  volume = {48},
  number = {1},
  pages = {332--362},
  doi = {10.1287/moor.2022.1264}
}

@article{fpv25,
  author = {Diodato Ferraioli and Paolo Penna and Carmine Ventre},
  title = {Two-way greedy: Algorithms for imperfect rationality},
  year = {2025},
  journal = {ACM Transactions on Economics and Computation},
  volume = {13},
  number = {4},
  eid = {17},
  doi = {10.1145/3760425}
}

@article{fv21,
  author = {Diodato Ferraioli and Carmine Ventre},
  title = {Approximation guarantee of {OSP} mechanisms: The case of machine scheduling and facility location},
  year = {2021},
  journal = {Algorithmica},
  volume = {83},
  pages = {695--725},
  doi = {10.1007/s00453-020-00771-x}
}

@inproceedings{gst25,
  author = {Vasilis Gkatzelis and Daniel Schoepflin and Xizhi Tan},
  title = {Clock auctions augmented with unreliable advice},
  year = {2025},
  booktitle = {Proceedings of {SODA}},
  pages = {2629--2655},
  doi = {10.1137/1.9781611978322.86}
}

@misc{golowich21,
  author = {Louis Golowich and Shengwu Li},
  title = {On the computational properties of obviously strategy-proof mechanisms},
  year = {2021},
  howpublished = {arXiv:2101.05149},
  url = {https://arxiv.org/abs/2101.05149}
}

@inproceedings{kw12,
  author = {Robert Kleinberg and S. Matthew Weinberg},
  title = {Matroid prophet inequalities},
  year = {2012},
  booktitle = {Proceedings of {STOC}},
  pages = {123--135},
  doi = {10.1145/2213977.2213991}
}

@inproceedings{lachish14,
  author = {Oded Lachish},
  title = {{$O(\log\log \mathrm{rank})$} competitive ratio for the matroid secretary problem},
  year = {2014},
  booktitle = {Proceedings of {FOCS}},
  pages = {326--335},
  doi = {10.1109/FOCS.2014.42}
}

@article{li17,
  author = {Shengwu Li},
  title = {Obviously strategy-proof mechanisms},
  year = {2017},
  journal = {American Economic Review},
  volume = {107},
  number = {11},
  pages = {3257--3287},
  doi = {10.1257/aer.20160425}
}

@misc{li19,
  author = {Shengwu Li},
  title = {Online appendix for {Obviously Strategy-Proof Mechanisms}},
  year = {2019},
  howpublished = {Section~1, corrigendum for Theorem~3},
  url = {https://www.aeaweb.org/content/file?id=10332}
}

@article{milgrom20,
  author = {Paul Milgrom and Ilya Segal},
  title = {Clock auctions and radio spectrum reallocation},
  year = {2020},
  journal = {Journal of Political Economy},
  volume = {128},
  number = {1},
  pages = {1--31},
  doi = {10.1086/704074}
}

@article{pycia23,
  author = {Marek Pycia and Peter Troyan},
  title = {A theory of simplicity in games and mechanism design},
  year = {2023},
  journal = {Econometrica},
  volume = {91},
  number = {4},
  pages = {1495--1526},
  doi = {10.3982/ECTA16310}
}

@inproceedings{ron24,
  author = {Shiri Ron},
  title = {Impossibilities for obviously strategy-proof mechanisms},
  year = {2024},
  booktitle = {Proceedings of {SODA}},
  pages = {19--40},
  doi = {10.1137/1.9781611977912.2}
}

@inproceedings{ron25,
  author = {Shiri Ron and Daniel Schoepflin},
  title = {On the power of randomization for obviously strategy-proof mechanisms},
  year = {2025},
  booktitle = {Proceedings of {AAAI}},
  pages = {14070--14078},
  doi = {10.1609/aaai.v39i13.33540}
}

@inproceedings{rubinstein16,
  author = {Aviad Rubinstein},
  title = {Beyond matroids: Secretary problem and prophet inequality with general constraints},
  year = {2016},
  booktitle = {Proceedings of {STOC}},
  pages = {324--332},
  doi = {10.1145/2897518.2897540}
}

@inproceedings{rs26,
  author = {Aviad Rubinstein and Sahil Singla},
  title = {Secretary, prophet, and stochastic probing via big-decisions-first},
  year = {2026},
  booktitle = {Proceedings of {STOC}},
  pages = {1242--1253},
  doi = {10.1145/3798129.3800835}
}

@article{samuel84,
  author = {Ester Samuel-Cahn},
  title = {Comparison of threshold stop rules and maximum for independent nonnegative random variables},
  year = {1984},
  journal = {The Annals of Probability},
  volume = {12},
  number = {4},
  pages = {1213--1216},
  doi = {10.1214/aop/1176993150}
}

@misc{singla26,
  author = {Sahil Singla},
  title = {The matroid secretary conjecture is true},
  year = {2026},
  howpublished = {arXiv:2609.14555},
  url = {https://arxiv.org/abs/2609.14555}
}

@article{troyan19,
  author = {Peter Troyan},
  title = {Obviously strategy-proof implementation of top trading cycles},
  year = {2019},
  journal = {International Economic Review},
  volume = {60},
  number = {3},
  pages = {1249--1261},
  doi = {10.1111/iere.12384}
}

@inproceedings{yan11,
  author = {Qiqi Yan},
  title = {Mechanism design via correlation gap},
  year = {2011},
  booktitle = {Proceedings of {SODA}},
  pages = {710--719},
  doi = {10.1137/1.9781611973082.56}
}

@inproceedings{zhang25,
  author = {Hanrui Zhang},
  title = {Clock auctions: Allocation-based characterization, computational complexity, and economic efficiency},
  year = {2025},
  booktitle = {Proceedings of {EC}},
  pages = {40--65},
  doi = {10.1145/3736252.3742493}
}

@misc{zhang26,
  author = {Hanrui Zhang},
  title = {Tight bounds for downward-closed prophet and secretary problems},
  year = {2026},
  howpublished = {arXiv:2611.16880},
  url = {https://arxiv.org/abs/2611.16880}
}

\end{document}